\documentclass[lettersize,journal]{IEEEtran}
\usepackage{amsmath,amsfonts,amssymb,mathtools,mathrsfs}
\usepackage{array}
\usepackage{hyperref}
\usepackage{svg}
\usepackage{textcomp}
\usepackage{stfloats}
\usepackage{url}
\usepackage{verbatim}
\usepackage{graphicx,color}
\usepackage{subfigure}
\usepackage{cite}
\usepackage[english]{babel}
\usepackage{amsthm}
\usepackage{algorithm,algpseudocode}

\newcommand{\vct}[1]{\boldsymbol{#1}}
\newcommand{\mtx}[1]{\boldsymbol{#1}}

\newcommand{\T}{\mathrm{T}}

\newcommand{\va}{\vct{a}}

\newcommand{\vf}{\vct{f}}

\newcommand{\vr}{\vct{r}}

\newcommand{\vu}{\vct{u}}
\newcommand{\vv}{\vct{v}}
\newcommand{\vw}{\vct{w}}
\newcommand{\vx}{\vct{x}}
\newcommand{\vy}{\vct{y}}

\newcommand{\valpha}{\vct{\alpha}}
\newcommand{\vbeta}{\vct{\beta}}

\newcommand{\veta}{\vct{\eta}}

\newcommand{\vtau}{\vct{\tau}}

\newcommand{\vphi}{\vct{\phi}}

\newcommand{\mA}{\mtx{A}}
\newcommand{\mB}{\mtx{B}}

\newcommand{\mD}{\mtx{D}}

\newcommand{\mF}{\mtx{F}}

\newcommand{\mL}{\mtx{L}}

\newcommand{\mId}{{\bf I}}

\newcommand{\RN}[1]{%
  \textup{\uppercase\expandafter{\romannumeral#1}}%
}

\begin{document}

\title{A Fast Beamspace Transformation for Conformal Arrays and Near-Field Signals}

\author{Nakul Singh, Lucia Torres, Coleman DeLude, and Justin Romberg
\thanks{N. Singh, L. Torres, C. DeLude, and J. Romberg, are all with the School of Electrical and Computer Engineering at the Georgia Institute of Technology.  Email: \{nsingh360, ltorres, cdelude3, jrom@ece\}.gatech.edu. This work was supported by CogniSense, one of seven centers in JUMP 2.0, a Semiconductor Research Corporation (SRC) program sponsored by DARPA, and a grant from Lockheed Martin.}
}



\maketitle

\begin{abstract}
Forming a large number of beams simultaneously is a core operation in array signal processing, and fast algorithms exist in both the narrowband and broadband regimes when the array is planar and the incident wavefront is a far-field plane wave. There are two settings of growing importance that lie outside of this setting: conformal arrays, in which sensors are mounted on a curved supporting structure, and sources in radiative near-field of a large-aperture array. In both, the sensor delays depart from the planar far-field model and destroy the structure that fast multi-beamformers rely on. 

We observe that in either case the delay departs from its planar far-field value only through the phase of a complex exponential, so that the conformal or near-field multi-beamformer can be written as an element-wise multiplicative low-rank correction to the standard planar far-field beamformer. 
As such, these multi-beamformers can be executed using a (small) number of applications of the planar far-field beamformer commensurate with the rank of the correction matrix.  We can also characterize this rank in physical terms, the vertical aperture induced by the surface in the conformal case, and the curvature-induced time aperture in the near-field case. Re-purposing an existing fast planar far-field multi-beamformer, we can form $B$ beams on an $M$-element array using $N$ snapshots in $\mathcal{O}(RM\log N + RB\log B)$ operations per sample, where $R$ is the correction rank. 

Numerical experiments show that this rank stays small and grows slowly with array size, so that the proposed beamformer approaches the
array gain of a true-time-delay beamformer at a small fraction of its cost.  The same construction, moreover, specializes to the narrowband regime with no change, so that a single framework covers both broadband and narrowband multi-beamforming.

\end{abstract}

\section{Introduction}
\label{sec:intro}

Simultaneously forming a large number of beams, or multi-beamforming, across the
spatial domain is a fundamental operation in array signal processing, underpinning
tasks such as detection, localization, and communication with many sources at
once. When the array is planar and the incident wavefront is well described by a
far-field plane-wave model, the delays across the array carry a structure that can
be exploited to form beams efficiently. Fast algorithms of this kind exist in both the
narrowband and the broadband regime. In the narrowband case a fast Fourier
transform (FFT) suffices, while the broadband case is more involved. There, the
recently proposed Fast Broadband Beamspace Transformation (FBST) attains the same
asymptotic complexity as the FFT while retaining true time-delay beamforming
performance~\cite{singh2025fastbroadbandbeamspacetransformation}.

Two increasingly important settings, however, fall outside this planar far-field
regime. First, sensors are often mounted on curved supporting structures rather
than flat surfaces, as in airborne radar, automotive, and aerospace platforms,
yielding conformal array geometries~\cite{josefsson2006conformal}. Second, as
arrays grow to hundreds or thousands of sensors to improve resolution and sensitivity, the radiative near-field expands, and sources at typical operating ranges increasingly fall within this near field~\cite{liu2024nearfieldcommunicationscomprehensivesurvey, chen2024nearfieldcommunicationsextremelylargescale}. In
both cases the propagation delays deviate from the planar far-field model and destroy the very structure that fast multi-beamformers depend on. Modeling these effects restores accuracy but forfeits the underlying structure, so the cost of multi-beamforming grows prohibitively.

In this paper, we develop a fast multi-beamforming algorithm for both conformal arrays and near-field processing that can be used in both the narrowband and broadband regimes.
The key observation is that multi-beamforming in both of these cases can be expressed as a low-rank correction to the planar far-field case.  
The transform matrix deviates from its planar far-field counterpart only through the phase of a complex exponential. 
Consequently the corrected beamspace matrix\footnote{We establish in Section \ref{sec:problem_form} what is meant by a beamspace matrix.} is the Hadamard (element-wise) product of the planar far-field beamspace matrix with a numerically low-rank correction matrix. Furthermore, the complex exponentials making up the entries of the correction matrix can be treated as
samples of a bandlimited signal, allowing a precise characterization of how the rank scales with the array and signal parameters.
The fast beamspace transformer for the conformal and near-field arrays thus consists of a handful of diagonally-scaled applications of the planar far-field multi-beamformers, and so is computationally efficient when the correction rank is small.

We develop these ideas in three parts. For conformal arrays we construct the correction matrix and characterize its rank in terms of the vertical aperture induced by the surface, with explicit rank estimates for geometries including the sphere and cylinder. For near-field beamforming we adopt the Fresnel approximation for the spherical-wave delay, and derive the low-rank structure for linear and planar arrays. Finally, we show that the entire framework generalizes to the broadband setting by applying it to the recently developed FBST \cite{singh2025fastbroadbandbeamspacetransformation} broadband multi-beamformer. In this work, we assume that the array is built using isotropic sensors, i.e., each sensor exhibits an identical response in all directions. Non-isotropic sensor responses will be considered in a future work.

\textit{Notation:} Boldface lowercase and uppercase letters denote vectors and matrices, respectively. We write $(\cdot)^T$, $(\cdot)^H$, $(\cdot)^{\star}$ and $(\cdot)^{-1}$ for the transpose, conjugate transpose, conjugate and inverse, and $\|\cdot\|_2$ and $\|\cdot\|_F$ for the Euclidean and Frobenius norms. The symbols $\odot$ and $\otimes$ denote the Hadamard (element-wise) and Kronecker products, $\mId$ the identity matrix, and $\mathbf{1}_N$ the all-ones vector of length $N$. 
If $\mA \in \mathbb{C}^{M \times N}$ is a matrix then, $[\mA]_{m,n}$ is the entry in the $m^{\text{th}}$ row and $n^{\text{th}}$ column, $[\mA]_{m,:}$ is its $m^{\text{th}}$ row, and $[\mA]_{:,n}$ its $n^{\text{th}}$ column. Throughout, several matrices are indexed by composite indices, which we separate from the row index by a semicolon. For example, if $\mB \in \mathbb{C}^{M \times KN}$ then, $[\mB]_{m;k,n}$ denotes the entry in the $m^{\text{th}}$ row and in the column indexed by the pair $(k,n)$, where $(k,n)$ is understood to have a one-to-one correspondence with the $KN$ columns of $\mB$. Composite indices are ordered column-major, meaning that the first index varies fastest, and the same convention applies when a composite index appears in the row position.

\section{Related Work}
\label{sec:related}

Fast multi-beamforming has been well explored for planar arrays operating under the far-field plane-wave model. 
In this regime, for narrowband signals the steering
vectors are pure phase shifts that can be applied using a spatial FFT to form $B\sim M$ beams in
$\mathcal{O}(M\log M)$ operations~\cite{vantrees2002optimum, 7942144}. This idea
underlies a family of low-complexity narrowband multi-beamformers, including
approximate-DFT and DCT-based transforms designed for energy-constrained
hardware \cite{Suarez2014MultiBeamRA, 7112356, 9064580, article_dct}. Broadband beamforming, on the other hand, is more challenging because propagation delays cannot be represented by a single phase shift. The classical remedies, delay-and-sum with
fractional-delay filters and sub-band processing, either introduce bias or
require long buffers and fine spectral resolution to control beam squint. Although faster implementations of these methods exist for multi-beamforming, they do not overcome their fundamental limitations \cite{vander1,vander2,pruned,quadtree}.

More recently, a formulation based on linear-inverse problem for broadband beamforming was developed in \cite{delude2023slepianbeamformingbroadbandbeamforming} that resolves the issues associated with the conventional methods mentioned above. Building on this framework, a fast multi-beamforming algorithm for broadband signals, FBST, was presented in \cite{singh2025fastbroadbandbeamspacetransformation}. The algorithm offers the same log-linear computational complexity as its narrowband counterpart while being free from the limitations of conventional broadband beamforming methods due to its linear-inverse problem design. All of these approaches, however, rely on a planar geometry and a
plane-wave model to deliver speed-up, which are exactly the assumptions that break in our setting.

Beamforming for conformal apertures and near-field sources has been studied
extensively, but rarely with fast simultaneous multi-beamforming in mind. The
conformal-array literature focuses mainly on pattern synthesis, element
orientation, and adaptive weight design for a single look direction, where
curvature is handled by per-element phase
compensation~\cite{josefsson2006conformal,9100156}. 
These works target weight synthesis and steering rather than the coherent formation
of a dense beam grid, and they remain narrowband. Near-field beamforming has
drawn significant interest driven by extremely large aperture arrays and
XL-MIMO~\cite{10496996, 10379539, 10220205}, with much of the work
characterizing the near-field regime and its
boundaries~\cite{sun2024differentiatenearfieldfar, liu2024nearfieldcommunicationscomprehensivesurvey, 9184098}
and designing beam-training and codebook strategies for spherical
wavefronts~\cite{9723331}. Several methods use a Fresnel approximation
and the resulting Fourier structure to reduce complexity, whether for
angle-range beam coverage~\cite{zhou2026lowcomplexitydesignbeamcoverage} or source
localization~\cite{wu2024fftenhancedlowcomplexitynearfieldsuperresolution}. These are again aimed at single-beam focusing, beam
training, or spectrum search, and not at forming many beams at once. As a result,
even in the narrowband regime we are not aware of any conformal or
near-field analog of the spatial FFT that efficiently forms a full grid of
beams simultaneously, and for broadband signals the gap is wider still.

To close this gap we draw inspiration from the low-rank correction technique introduced in \cite{ruizantolin2017nonuniformfastfouriertransform} where the authors evaluated a non-uniform fast Fourier transform (NUFFT) as a sum of a few diagonally scaled FFTs. This idea has since been used well beyond its original
numerical-analysis context, for example to accelerate Fourier-domain beamforming
in plane-wave ultrasound
imaging~\cite{9593724} and to process coprime-sampled OFDM sensing waveforms at near-FFT cost in integrated sensing and communication~\cite{10570265}. Here the same construction corrects for the delay mismatch introduced by array geometry and wavefront curvature.

\section{Problem Formulation}\label{sec:problem_form}
We have a signal $s(t)$ with bandwidth $\Omega$, impinging on an $M$ element array. The signal is modulated to a carrier frequency $f_c$, i.e., the signal is spectrally supported over the region $[f_c-\Omega,f_c+\Omega]$. The angle of arrival of the signal is given by the spherical angle $\Theta = (\theta,\phi)$ where $\theta$ is the elevation measured from the $z-$axis and $\phi$ is the azimuth angle (in the $xy-$plane) measured from the $x-$axis. We assume that the array is center calibrated so that the delays are measured wrt the origin or the array center. Any changes to the array configuration, as in the case of conformal arrays, will be discussed in the corresponding sections. The received signal is demodulated at each sensor to get a baseband signal as
\begin{align*}
    y_{m}(t) = e^{-j2\pi f_c t }\underbrace{\left(e^{j2\pi f_c (t-\tau_m(\Theta))}s(t - \tau_m(\Theta))\right)}_{\text{modulated $s_m(t)$}} + \text{noise}\\
    \implies y_m(t) = e^{-j2\pi f_c \tau_m(\Theta)}s(t-\tau_m(\Theta)) + \text{noise}.
\end{align*}
In the above expression $\tau_{m}(\Theta)$ is the delay experienced by the signal at the $m^{\text{th}}$ sensor. In the far-field regime the delay can be expressed as
\begin{align}\label{eq:delay_u}
\tau_m(\Theta) = \frac{\vx_m^T\vu}{c}, \ \vu = \begin{bmatrix}
    \sin\theta\cos\phi\\
    \sin\theta\sin\phi\\
    \cos\theta
\end{bmatrix},
\end{align}
where $\vx_m$ is the location of the sensor in the standard coordinate system, $\vu$ is the normal along the direction of the incoming signal, and $c$ is the speed of light. In uniform linear/planar arrays we assume that the inter-sensor distance is set to $\frac{\lambda}{2}$ with wavelength $\lambda = \frac{c}{f_c + \Omega}$ to avoid spatial aliasing over the entire frequency band. For the conformal array discussion we stick to the far-field delay in \eqref{eq:delay_u}, the near-field delay expression is discussed in  Section~\ref{sec:near_field}.

The demodulated signal $y_m(t)$ is sampled uniformly every $T_s \leq \frac{1}{2\Omega}$ second at locations $t_n = nT_s$ to produce the samples
\begin{align}\label{eq:samples_1}
    y_{m,n} = e^{-j2\pi f_c\tau_m(\Theta)}s(t_n - \tau_m(\Theta)) + \text{noise},
\end{align}
where $n$ is the sample index. We refer to the ensemble of $M$ sensor outputs for a fixed sample index $n$ as a ``snapshot" of the array. For narrowband signals, the array samples in a snapshot are clustered close to each other allowing per-snapshot processing of the samples. Moreover, since $\Omega \ll f_c$ we can use $\lambda \approx \frac{c}{f_c}$, making the inter-sensor distance depend only on the carrier frequency. To get the narrowband system model, with a single snapshot, \eqref{eq:samples_1} can be vectorized into the standard form
\begin{align}\label{eq:narrowband_eq}
    \vy = \va(\Theta)s(t) + {\veta},
\end{align}
where $\vy \in \mathbb{C}^{M \times 1}$ is the recorded array measurement vector in each snapshot, $[\va(\Theta)]_m = e^{-j2\pi f_c \tau_m(\Theta)}$ is the steering vector associated with the direction of arrival $\Theta$ and $\veta \in \mathcal{N}(0,\sigma^2 \mId)$ is additive white noise.

The end goal in multi-beamforming is to form multiple beams efficiently, covering the entire angular space. A beam in a particular direction $\Theta_b$ simply amounts to combining the samples in \eqref{eq:samples_1} coherently to produce Nyquist samples estimating $\{s(t_n)\}_{n=1}^N$, assuming that the signal $s(t)$ was incident from direction $\Theta_b$. 

\subsection{Narrowband multi-beamforming}\label{subsec:narrowband}
In the narrowband regime, looking in multiple directions $\{\Theta_b\}_{b=1}^B$ amounts to performing the matrix-vector product
\begin{align}\label{eq:narrowband_multi}
    \begin{bmatrix}
        w_{\Theta_1}\\
        \vdots\\
        w_{\Theta_b}
    \end{bmatrix} = \underbrace{\begin{bmatrix}
        \va^H(\Theta_1)\\
        \vdots\\
        \va^H(\Theta_b) \\
    \end{bmatrix}}_{\mF_p}\vy,
\end{align}
where $\mF_p \in \mathbb{C}^{B \times M}$ is the planar beamspace matrix essentially applying a spatial matched filter for each direction $\Theta_b$. A naive computation of the beam coefficients $\{w_{\Theta_b}\}_{b=1}^B$ requires $\mathcal{O}(BM)$ computations and can pose a significant bottleneck for large arrays forming $B \sim M$ beams.

When working with far-field delay model, $\tau_m$ is linear in the sensor indices, therefore for a uniform planar array (UPA), choosing $\{\Theta_b\}_{b=1}^B$ such that the look angles are equispaced in sine-space makes $\mF_p$ a discrete Fourier transform (DFT) matrix \cite{vantrees2002optimum}. Consequently the beam coefficients can be obtained from $\vy$ using a two-dimensional FFT, so all $B\!\sim\!M$ beams are formed in $\mathcal{O}(M\log M)$ operations. Even when the array is not uniform but remains planar there are efficient alternatives like the type-1\footnote{A type-1 NUFFT takes nonuniform samples to a uniform freqeuncy grid; a type-2 NUFFT takes uniform samples to nonuniform frequencies; and a type-3 NUFFT takes nonuniform samples to nonuniform frequencies.} 2D non-uniform fast Fourier transform (NUFFT) \cite{barnett2020aliasingerrorexpbetasqrt1z2} that has the same log-linear time complexity. 

However type-1 NUFFTs cannot be applied when the array becomes non-planar as in the case of conformal distortions. For instance, suppose we have a 3-dimensional array with sensors placed at $\{(x_m,y_m,z_m)\}_{m=1}^M$ (an example is shown in Figure~\ref{fig:planar_wrap_sphere} below).  The beam samples are evaluated as
\begin{align}\label{eq:beam_coeff_narrow_conformal}
    w_{\Theta_b} = \sum_{m} y_m e^{j2\pi \frac{x_m\sin\theta_b\cos\phi_b + y_m\sin\theta_b\sin\phi_b + z_m \cos\theta_b}{\lambda}}.
\end{align}
In its most general form , \eqref{eq:beam_coeff_narrow_conformal} is a type-3 3D-NUFFT over the spatial coordinates $\vx^T_m = [x_m, y_m, z_m]$ and spatial frequencies $\vf^T_b = [\frac{\sin\theta_b\cos\phi_b}{\lambda}, \frac{\sin\theta_b\cos\phi_b}{\lambda}, \frac{\cos\theta_b}{\lambda}]$. Note that even when the planar coordinates $(x_m,y_m)$ are equidistant, and the look-directions are uniform in the first two spatial frequencies, the transform still remains a type-3 3D-NUFFT. 

\begin{figure}[h]
    \centering  \includegraphics[width=0.6\linewidth]{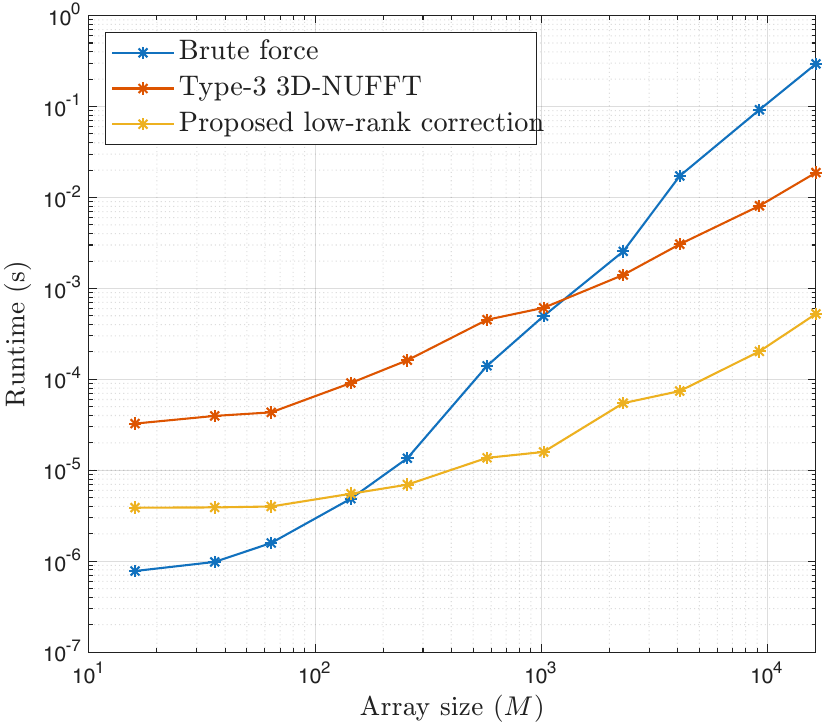}
    \caption{\sl Multi-beamforming runtime vs. array size for a conformal array obtained by wrapping a planar array around a cylinder with a radius five times the planar aperture. We can observe that compared to the proposed low-rank method, type-3 3D-NUFFT has significant computational overhead.}
    \label{fig:nufft_runtime}
\end{figure}

A type-3 3D-NUFFT can evaluate \eqref{eq:beam_coeff_narrow_conformal} for multiple look directions in log-linear time, but it carries substantial overhead relative to the FFT or a type-1 or type-2 NUFFT~\cite{barnett2019parallelnonuniformfastfourier,barnett2020aliasingerrorexpbetasqrt1z2},
and the interpolating grid it builds is sensitive to the placement of the
nonuniform nodes~\cite{Tolley_2025}. Additionally, efficient hardware implementations have
advanced rapidly for FFTs and types-1 and -2 NUFFTs~\cite{shih2021cufinufftloadbalancedgpulibrary,fischill2026performanceportablemassivelyparalleldistributed}
while type-3 transforms have received scarce attention.  Beyond these practical costs, a three-dimensionl
transform introduces unnecessary overhead, as a conformal array is parametrized by a
surface $f(x,y)$, so both the spatial sampling and the look directions carry only two
degrees of freedom. Similar comments apply to the near-field case and are discussed in more detail in Section~\ref{sec:near_field}.

To illustrate the computational cost of the type-3 NUFFT, Fig.~\ref{fig:nufft_runtime} compares the runtime of evaluating \eqref{eq:beam_coeff_narrow_conformal} with a type-3 3D-NUFFT and with the proposed low-rank algorithm for a cylindrical array\footnote{The cylindrical geometry is detailed in Section~\ref{subsec:cylindrical}.}, with both methods matched in accuracy. Although the two algorithms share a similar asymptotic scaling, the type-3 NUFFT carries a much larger constant overhead. It is roughly an order of magnitude slower than the low-rank algorithm across all array sizes, and it remains slower than brute-force matrix-vector multiplication for arrays of up to about a thousand elements.

Motivated by these drawbacks of a general type-3 3D-NUFFT, we develop a low-rank framework that allows us to reuse FFTs or type-1 2D-NUFFTs for multi-beamforming. The method achieves the same asymptotic complexity as the general transform while dispensing with the interpolating grid entirely. Our method requires only a few diagonal corrections applied to the beam vector and the array measurement vector and can be computed efficiently. We first sketch the overarching idea of our method and then discuss in detail how it can be applied to both the conformal and near-field settings. 

\subsection{Low rank framework}
The central observation of our framework is that for conformal arrays and most distances in the near-field, we can express the corresponding beamspace matrices as element wise product between the planar beamspace matrix and a low rank correction matrix. Mathematically, if $\mF$ is the corrected beamspace matrix then
\begin{align*}
    \mF &= \mF_p \odot \mL, \ \mL = \sum_{r=1}^{R}\sigma_r\vu_r\vv_r^H,
\end{align*}
where $\mF_p$ is the planar beamspace matrix in \eqref{eq:narrowband_multi} and $\mL$ is a low rank matrix with rank $R$. 

To the best of our knowledge, this element-wise product based low-rank decomposition was first introduced in \cite{ruizantolin2017nonuniformfastfouriertransform}, where it was used to express the NUFFT as a low-rank correction to a uniform-grid FFT. Both FFT and NUFFT matrices are composed of complex exponentials, therefore, the discrepancy between the uniform and nonuniform grids can be represented at the level of the phase of the exponential, which leads to an element-wise multiplicative correction between the corresponding matrices.

Interestingly, a similar structure arises in our setting. For both conformal arrays and near-field processing, the dominant deviation from the planar far-field model appears through the propagation delays. Although these delays deviate in different ways, they enter the beamspace matrix through the phase of a complex exponential. Therefore, an element-wise-product formulation is a natural way to represent the corresponding low-rank correction. In particular, each entry of the correction matrix $\mL$ is a complex exponential evaluated at the "residual" delay, defined as the difference between the conformal or near-field delay and a corresponding planar far-field delay.

With a low rank decomposition for $\mL$ we can express the beamspace matrix as
\begin{align*}
    \mF &= \sum_{r=1}^{R}\sigma_r\mD_{\vu_r}\mF_p\mD_{\vv^H_r},
\end{align*}
where $\mD_u$ is a diagonal matrix with the singular vector $\vu$ along its diagonal. Thus applying $\mF$ to $\vy$ amounts to applying a diagonal matrix to $\vy$ in $\mathcal{O}(RM)$ operations per sample, $\mF_p$ to the ``corrected" array observations in $\mathcal{O}(RM\log M)$ operations per sample and finally a diagonal correction on all the beamvectors in $\mathcal{O}(RB)$ operations per sample. Hence, the asymptotic time complexity scales as $\mathcal{O}(RB\log B)$ operations per sample for $B \sim M$ beams. When the rank of the correction $\mL$ is small, 
the cost applying the conformal or near-field beamspace matrix $\mF$ will be only slightly more than fast planar beamspace matrix $\mF_p$.

We will also show how we can characterize the rank $R$ in terms of the array parameters.
The central idea is to interpret the complex exponentials associated with the "residual" delay as samples of a bandlimited signal. Under this view, an $\Omega_R$-bandlimited signal observed over a time interval $T_R$ has approximately $\lceil 2\Omega_R T_R\rceil$ degrees of freedom \cite{MOORE2004208,book_slepian}, providing a systematic way to estimate $R$. We will use this interpretation in both the conformal and near-field settings to estimate $R$ and to construct the low-rank matrix $\mL$ in a principled manner using the Slepian functions \cite{delude2023slepianbeamformingbroadbandbeamforming}.

In the next section, we consider the conformal-array case and study the construction of the low-rank correction matrix $\mL$, along with the conditions under which its rank $R$ remains small. For clarity, we focus on conformal arrays obtained by wrapping planar arrays over curved surfaces, which represent one of the most common configurations in practice \cite{9100156,josefsson2006conformal}. However, the same framework also extends to conformal arrays derived from linear arrays.

\section{Conformal multi-beamforming}\label{sec:confomrla_Array}
We specify a conformal array by mapping  uniform planar array onto a smooth surface.
The planar array has $M$ sensors at locations $\vx_m = (x_m,y_m,0)$, arranged in a uniform $\sqrt{M}\times\sqrt{M}$ grid centered at the origin. The smooth surface  onto which the sensors are mapped is specified by $z=f(x,y)$.  While multiple projection strategies are possible, any non-developable surface (i.e., with non-zero Gaussian curvature) necessarily induces geometric distortion; for instance, stereographic projection on spherical surfaces preserves angles but not inter-sensor distances. 

For simplicity, we adopt a vertical projection that maps each sensor along the $z$-axis onto the surface. (This approach can be adapted to more general projection schemes that induce a non-uniform perturbation on the planar grid by using a type-1 2D-NUFFT in place of the standard FFT below.) Keeping the origin of the system the same as for the "virtual" planar array the new coordinates of the sensors are given by
\begin{equation}\label{eq:sensor_pos}
\vx_m = \begin{bmatrix}
    x_m\\
    y_m\\
    f(x_m,y_m)
\end{bmatrix}.
\end{equation}
The delays for this three-dimensional array placement then generalize to
\begin{equation}\label{eq:delay_surf}
    \tau^c_{m}(\Theta) = \frac{x_m\sin{\theta}\cos{\phi} + y_m\sin{\theta}\sin{\phi} + f(x_m,y_m)\cos{\theta}}{c}.
\end{equation}
Following the narrowband model in \eqref{eq:narrowband_eq}, in case of conformal arrays, for each entry of the steering vector we can write
\begin{align}
    [\va_c(\Theta)]_{m} &= [\va(\Theta)]_{m} \cdot e^{-j2\pi f_c \frac{f(x_m,y_m)\cos\theta}{c}}\\
    \implies\va_{c}(\Theta) &= \va(\Theta) \odot \vv_c(\Theta),\notag
\end{align}
where $\va_{c}(\Theta)$ is the steering vector for the conformal array, $\va(\Theta)$ is the steering vector for a planar array and $\vv_c(\Theta) \in \mathbb{C}^{M \times 1}$ forms an element wise correction vector. As a result, we can simplify the beamspace matrix for the surface, $\mF_c$ as
\begin{align*}
    \mF_c &= \begin{bmatrix}
        \va_c^H(\Theta_1)\\
        \va_c^H(\Theta_2)\\
        \vdots\\
        \va_c^H(\Theta_B)
    \end{bmatrix} = \begin{bmatrix}
        \va^H(\Theta_1) \odot \vv^H_c(\Theta_1)\\
        \va^H(\Theta_2) \odot \vv^H_c(\Theta_2)\\
        \vdots\\
        \va^H(\Theta_B) \odot \vv^H_c(\Theta_B)\\
    \end{bmatrix}\\
    \implies\mF_c &= \mF_p \odot \underbrace{\begin{bmatrix}
        \vv^H_c(\Theta_1)\\
        \vv^H_c(\Theta_2)\\
        \vdots\\
        \vv^H_c(\Theta_B)
    \end{bmatrix}}_{\mL_c \in \mathbb{C}^{B\times M}} = \mF_p \odot \mL_c.
\end{align*}
For a low rank correction $\mL_c$, one can truncate its singular value decomposition (SVD) at a nominal rank $R_c$ to get
\begin{align}\label{eq:lc_svd}
    \mF_c \approx \mF_p \odot \left(  \sum_{r=1}^{R_c} \sigma^c_r \vu^c_r\vv_r^{c H}  \right)\\
    \implies \mF_c \approx \sum_{r=1}^{R_c} \sigma^c_r\mD_{\vu_r^c}\mF_p\mD_{\vv^{c H}_r}.\notag
\end{align}
We now establish the conditions under which $\mL_c$ is (to a very close approximation) low rank and, en route, develop another viable low-rank approximation  that can be concretely computed using Slepian functions \cite{6773659}.

Each row in the matrix $\mL_c$ can be written as
\begin{align}\label{eq:narrowband_timesamp}
    [\mL_c]_{b,:} = e^{j 2\pi f_c \cos(\theta_b) \Tilde{\vtau}}, \text{where }[\Tilde{\vtau}]_m = \frac{f(x_m,y_m)}{c}.
\end{align}
We interpret each row in $\mL_c$ as a sinusoid at frequency $f_c\cos(\theta)$ sampled at locations $\Tilde{\vtau}$ given in \eqref{eq:narrowband_timesamp}. Note that these sampling locations are shared across all the rows and only the sinusoid frequency changes with the look direction through $\cos\theta_b$. For a planar array the elevation satisfies
$0\leq \theta_b \leq \frac{\pi}{2}$, so every row of $\mL_c$ lies in the frequency
band $[0,f_c]$. Finding a low-rank approximation of $\mL_c$ is
therefore equivalent to finding a compact representation for its bandlimited rows. For exactly this class of signals, the Slepian functions are known to provide such a representation \cite{6773659,6773660,delude2023slepianbeamformingbroadbandbeamforming}, and each row admits the continuous-time expansion
\begin{align*}
    e^{j2\pi f_c \cos\theta_b t} &= \sum_{r=1}^{\infty} \alpha_{b,r} \phi_r(t),\\
    &t\in \Big[\min_{m}\tfrac{f(x_m,y_m)}{c},\,\max_{m}\tfrac{f(x_m,y_m)}{c}\Big],
\end{align*}
where $\{\phi_r(t)\}$ are the Slepian functions. A detailed exposition on these Slepian functions can be found in \cite{delude2023slepianbeamformingbroadbandbeamforming,MOORE2004208}. 

Since the function being approximated is bandlimited, the above summation can be truncated to a finite number of terms $R_c$, also the rank in our case, with just a marginal increase in the bias incurred. Furthermore, the rank $R_c$ can be characterized using the time-bandwidth product \cite{book_slepian} as
\begin{align}\label{eq:rank_conformal}
    R_c = \lceil f_c T_z \rceil + L,
\end{align}
where $T_z$ is the "vertical aperture" along the $z-$axis given by
\[
T_z = \max_{m}\frac{f(x_m,y_m)}{c} - \min_{m}\frac{f(x_m,y_m)}{c},
\]
and $L$ is a small constant that can be fine-tuned to the required level of accuracy. Although principled methods exist for choosing $L$ \cite{percival1993spectral,delude2023slepianbeamformingbroadbandbeamforming}, it scales only logarithmically with the time-bandwidth product and the desired accuracy, and is therefore effectively a small constant in practice. Consequently, as long as the aperture $T_z$ is small (compared to the planar aperture of the array), the rank $R_c$ required to approximate $\mL_c$ is going to be small.

With the Slepian decomposition in place, the low-rank matrix $\mL_c$ can be written as
\begin{align*}
    \mL_c = \begin{bmatrix}
        \valpha^T_1\\
        \valpha^T_2\\
        \vdots\\
        \valpha^T_B
    \end{bmatrix}\mA_{\vphi}^T,
\end{align*}
where $\mA_{\vphi}\in\mathbb{C}^{M \times R_c}$ has the Slepian functions $\{\phi_r(t)\}$ as the columns sampled according to $\Tilde{\vtau}$ in \eqref{eq:narrowband_timesamp} and $[\valpha_b]_r \equiv \alpha_{b,r}$. There are several ways to evaluate the coefficients $\{\alpha_{b,r}\}$. Conveniently, the exact function is known to us in advance, and since
$\{\phi_r(t)\}$ form an orthobasis over the finite vertical aperture, each
coefficient follows directly from an inner product
\begin{align}\label{eq:alpha_inner}
    \alpha_{b,r} = \langle e^{j2\pi f_c\cos\theta_b t}, \phi_r(t)\rangle.
\end{align}
Alternatively, the coefficients can be obtained using a least squares over the
discrete sampling locations $\Tilde{\vtau}$ (similar to the optimization program in \cite{delude2023slepianbeamformingbroadbandbeamforming}). The coefficients are then given by
\begin{align}\label{eq:alpha_ls}
    \valpha_b = (\mA_{\vphi}^H\mA_{\vphi})^{-1}\mA_{\vphi}^H\vv^{\star}_c(\Theta_b).
\end{align}
Assuming the inner product is a one-dimensional integration requiring $\mathcal{O}(1)$ operations, the former approach for computing the coefficients might be more computationally efficient than the least squares one, since \eqref{eq:alpha_ls} requires $\mathcal{O}(R_cMB)$ operations whereas \eqref{eq:alpha_inner} solves in only $\mathcal{O}(R_c B)$ operations.

As suggested earlier, a different route altogether
is to bypass the Slepian construction and instead truncate the SVD of $\mL_c$ as in \eqref{eq:lc_svd},
using $R_c$ in \eqref{eq:rank_conformal} as the cutoff. Regardless of the approach, these computations can be performed offline whenever the surface geometry and other relevant quantities are known, leaving the real-time operations unaffected. The Slepian construction 
is nevertheless appealing when there is potential for parallelization, since all coefficients
can be computed in parallel.

\begin{figure}
\centering
    \subfigure[]{\includegraphics[width=0.23\textwidth]{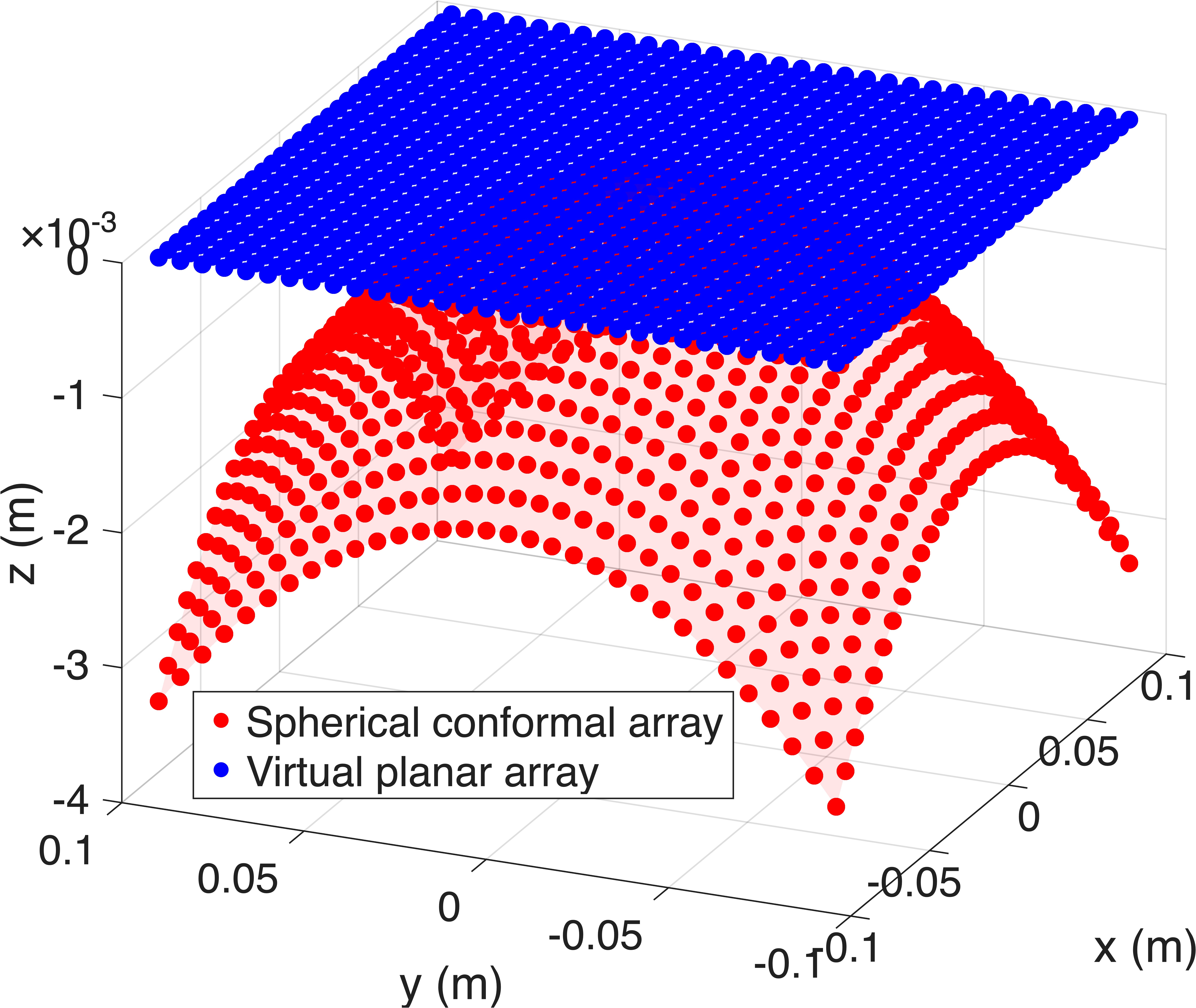} \label{fig:planar_wrap_sphere}}
    \subfigure[]{\includegraphics[width=0.23\textwidth]{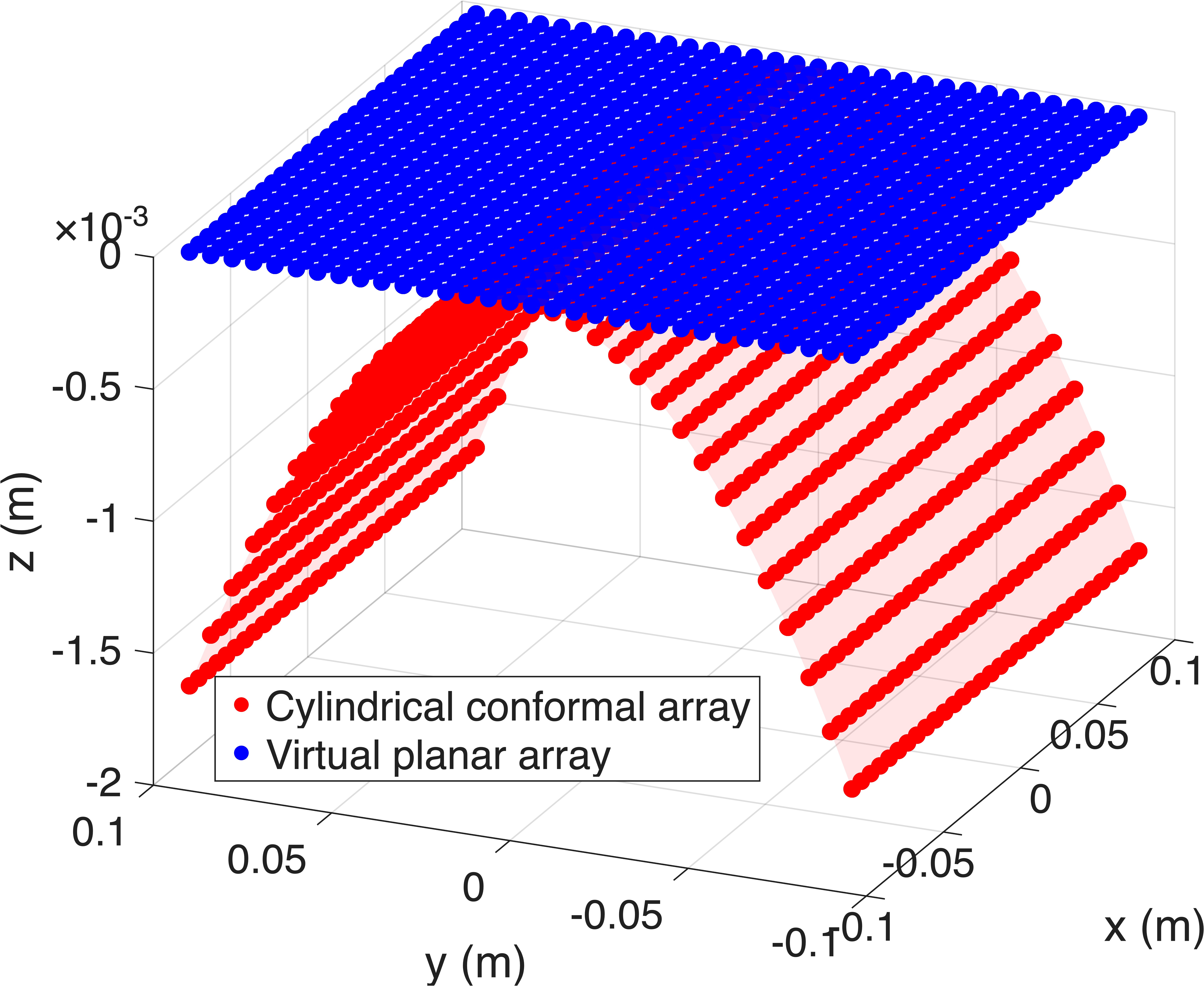} \label{fig:planar_wrap_cylinder}}
    \caption{\sl (a) An $M=1024$-element equispaced square grid UPA wrapped onto a sphere with a radius ten times ($a_0=10$) the aperture. (b) An $M=1024$-element equispaced square grid UPA wrapped onto a cylinder with a radius ten times ($a_0=10$) the aperature. Note that the $z$-axis is not to scale with the $x$- and $y$-axes in order to more clearly show the curvature in both figures. At scale, this curvature is less dramatic.}
\end{figure}

It is worth highlighting that the rank $R_c$ in \eqref{eq:rank_conformal} doesn't scale with the number of beams formed; it only depends on the carrier frequency, and the vertical aperture induced by the surface. Furthermore, the rank estimate in \eqref{eq:rank_conformal} is valid for any arbitrary surface identified by $f(x,y)$.

We now analyze representative surfaces, such as spherical and cylindrical geometries, to show that a small vertical aperture $T_z$ induces a small rank $R_c$. While these surfaces are considered for illustration, the proposed method also applies to more general surfaces.

\subsection{Spherical Surface}\label{subsec:spherical}

We are given a sphere with radius $S$ centered at $(0,0,-S)$ that we wrap the array sensors around. The surface equation in this case is given by
\[
f(x_m,y_m) = \sqrt{S^2 - (x_m^2 + y_m^2)}-S.
\]
This wrapping map is applied to a uniform planar array with planar aperture (diagonal length in meters)
\[
D_p = \left(\frac{\sqrt{M}-1}{\sqrt{2}}\right)\lambda.
\]
We take the radius $S = a_0 D_p$ for a large constant $a_0$. Figure \ref{fig:planar_wrap_sphere} illustrates how the ``virtual'' UPA is mapped onto the spherical conformal array. For a large $a_0$ we can use the Taylor series approximation on $f(x,y)$ to get
\begin{align*}
    f(x_m,y_m) &\approx -\frac{x_m^2 + y_m^2}{2S}\\
    \implies \min_m f(x_m,y_m) &= -\frac{D_p}{8a_0}, \quad \max_m f(x_m,y_m) = 0\\
    \implies T_z &= \frac{D_p}{8a_0 c}.
\end{align*}
This gives an estimate of the rank
\begin{align}\label{eq:rank_spherical_conformal}
    R_c = \left\lceil\frac{\sqrt{M}-1}{8\sqrt{2}a_0}\right\rceil + L.
\end{align}
A small value of $L$ suffices to obtain a good approximation for the beamspace matrix of the sphere-wrapped array \cite{delude2023slepianbeamformingbroadbandbeamforming}. For example, a 4096-element planar array wrapped around a sphere with a radius 10 times the planar aperture amounts to a rank correction $R_c = 5$. 
\subsection{Cylindrical Surface}\label{subsec:cylindrical}
Similar to the previous setup, we consider a planar array wrapped around a cylinder of radius $S = a_0 D_p$, where $a_0$ is a large constant (depicted in Figure \ref{fig:planar_wrap_cylinder}). The cylinder's axis runs parallel to the $y-$axis and is represented by the line $z=-S$ in the $zy$ plane. The surface equation is
\begin{align*}
    f(x_m,y_m) = \sqrt{S^2 - y_m^2} - S.
\end{align*}
For large $a_0$ we can approximate it as
\begin{align*}
    f(x_m,y_m) &\approx -\frac{y^2}{2S}\\
    \implies \min_{m}f(x_m,y_m) &= -\frac{D_p}{16 a_0}, \ \max_{m}f(x_m,y_m)=0,\\
    \therefore \ T_z &= \frac{D_p}{16a_0 c}.
\end{align*}
Hence for a cylinder the rank can be estimated as
\begin{align}\label{eq:rank_cylindrical_conformal}
    R_c = \left\lceil\frac{\sqrt{M}-1}{16\sqrt{2}a_0}\right\rceil + L.
\end{align}
The rank estimate is smaller than that of a sphere, which makes sense intuitively since a cylinder is a singly curved surface, whereas a sphere is doubly curved.

\begin{figure}
    \centering
    \subfigure[]{\includegraphics[width=0.23\textwidth]{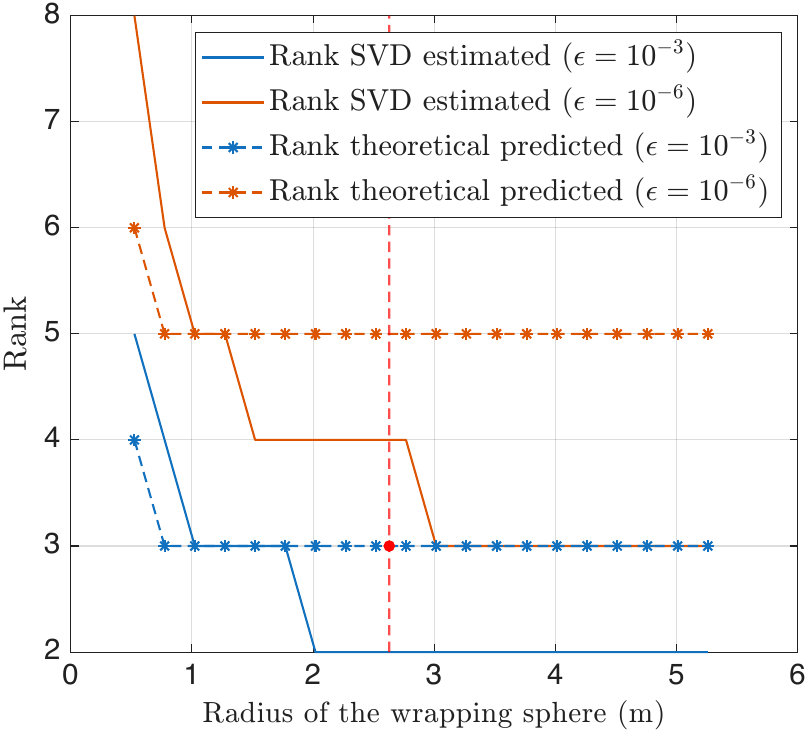}\label{fig:upa_sphere_rank_vs_radius}}
    \subfigure[]{\includegraphics[width=0.23\textwidth]{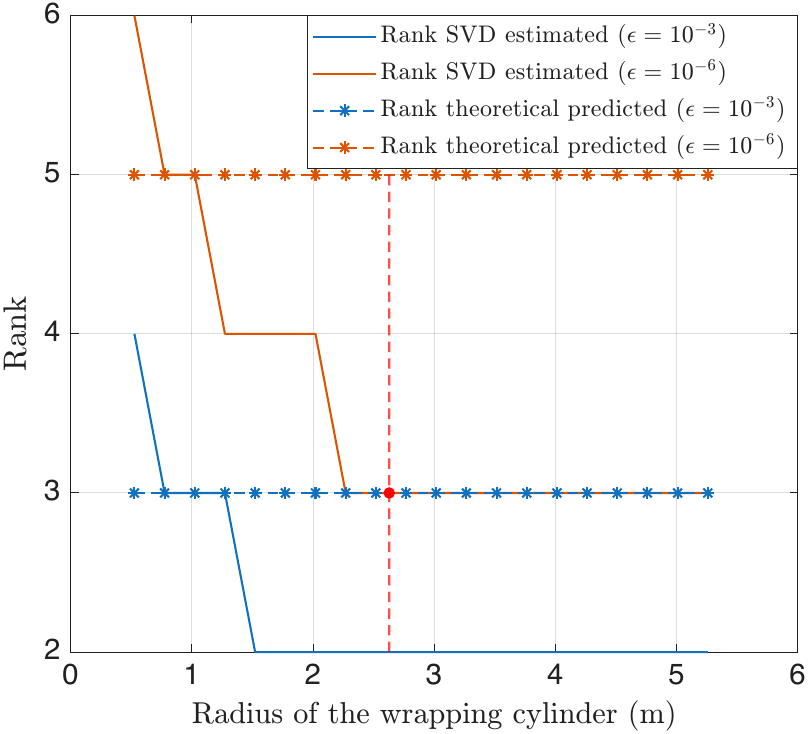}\label{fig:upa_cylinder_rank_vs_radius}}
    \caption{\sl (a) Rank ($R_c$) vs. the radius of the spherical suface ($S$) for an array with $M=1024$ elements. The solid lines denote the rank estimated via SVD truncation whereas the dashed line illustrate the rank estimated via \eqref{eq:rank_spherical_conformal}. (b) Rank ($R_c$) vs. the radius of the cylindrical suface ($S$) for an array with $M=1024$ elements. The solid lines denote the rank estimated via SVD truncation whereas the dashed line illustrate the rank estimated via \eqref{eq:rank_cylindrical_conformal}. In both figures, the vertical red-dashed line denotes the rank values used in the beamforming experiments in \ref{subsec:numerical_conformal}.}
\end{figure}



Figures~\ref{fig:upa_sphere_rank_vs_radius} and
\ref{fig:upa_cylinder_rank_vs_radius} plot the rank against the radius of the
conformal surface for a fixed planar array of size
$M=1024$\footnote{The remaining simulation parameters are as detailed in
Section~\ref{subsec:numerical_conformal}.}. The solid lines denote the rank
obtained by truncating the SVD of $\mL_c$ at
$R_c = \#\{i: \sigma_i/\sigma_1 > \epsilon\}$, shown for
$\epsilon = \{10^{-3},10^{-6}\}$ where $\{\sigma_i\}$ are the singular values of $\mL_c$ arranged in non-increasing order. The dashed lines give the corresponding
estimates from \eqref{eq:rank_spherical_conformal} and
\eqref{eq:rank_cylindrical_conformal}, with $L$ tuned accordingly for each $\epsilon$. We can observe that the estimates track the underlying rank structure closely, and the rank itself stays
small across a large range of radius values.

We now turn to near-field beamforming, where the same low-rank machinery applies,
albeit in a setting where the structure is dictated by wavefront curvature rather
than surface geometry. Throughout the following discussion, the arrays
are assumed to be planar.

\section{Near-field multi-beamforming}\label{sec:near_field}

Propagation regimes are commonly classified based on the distance $r$ of the source from the array; we adopt the standard definitions used in the wireless communications literature \cite{10220205}. Most fast multi-beamforming algorithms work under the uniform plane wave (UPW) assumption, which is valid in the far-field but fails to capture the curvature of spherical wavefronts in the near-field. Here, we extend the efficiency of fast multi-beamformers to the uniform spherical wave (USW) regime, where amplitude variations across the array are negligible while phase variations due to wavefront curvature remain significant \cite{lu2021communicatingextremelylargescalearraysurface}. This regime captures the dominant near-field effects while preserving sufficient structure for efficient multi-beamforming. Extending the model further into the non-uniform spherical wave (NUSW) regime yields negligible gains for the problem considered here, since amplitude variations decay rapidly and are only significant for propagation distances comparable to the array aperture \cite{liu2024nearfieldcommunicationscomprehensivesurvey}.

Accordingly, we focus on propagation distances satisfying $r \gtrsim 5D_p$, where $D_p$ is the array aperture and $r$ is the distance of the source from the origin, ensuring operation within the USW region, while remaining below the far-field boundary characterized by the Rayleigh distance $r \gtrsim \frac{2D_p^2}{\lambda}$ \cite{9184098,sun2024differentiatenearfieldfar}. In our experiments, we adopt a conservative upper bound $r \lesssim \frac{8D_p^2}{\lambda}$ \cite{9977582,11268581}, thereby restricting attention to the near-field region where spherical wave effects are non-negligible. Thus our range of interest for multi-beamforming in the near-field is
\begin{align}\label{eq:range}
    5D_p\leq r\leq \frac{8D_p^2}{\lambda}.
\end{align}

For ease of exposition, we present the following discussion with uniform linear and planar arrays that are symmetric around the origin. It is straightforward to extend the arguments to non-uniform linear and planar arrays. Consider a source signal located at $\vr = -r[\sin{\theta}\cos{\phi}, \sin{\theta}\sin{\phi}, \cos{\theta}]^T$ relative to the origin. The distance $r$ is assumed to be such that the source lies in the USW region according to \eqref{eq:range}. For the spherical wave propagation model, the delays observed by the sensors of an $M$-element array are
\begin{align}\label{eq:delay_spherical}
    \tau^s_{m}(\Theta) = \frac{\vert\vert \vx_m - \vr \vert\vert_2 -r}{c}.
\end{align}
The structure of these delays is not compatible   with the far-field plane-wave propagation model. Developing a low-complexity solution with the exact form of the delay as given in \eqref{eq:delay_spherical} is non-trivial; hence, we work with the frequently used Fresnel approximation \cite{9723331,10220205}. Fresnel delays provide an accurate estimate for the delays in the USW region by using a second-order Taylor expansion of \eqref{eq:delay_spherical}. Ignoring higher order powers of $\frac{1}{r}$ the Fresnel delay is given by
\begin{align}\label{eq:fresnel_delay_1}
    \tau_m^f(\Theta) = \frac{\vx_m^T\vu}{c} + \frac{\vert\vert \vx_m\vert\vert^2_2 - (\vx_m^T\vu)^2}{2rc},
\end{align}
where $\vu$ is the normal vector defined in \eqref{eq:delay_u}. Although multi-beamforming with Fresnel delays could in principle be formulated as a type-3 NUFFT, the associated baggage discussed in Section~\ref{subsec:narrowband} makes this a less appealing approach. Alternatively, we can interpret the Fresnel delay in \eqref{eq:fresnel_delay_1} as the far-field delay plus some correction factor inversely proportional to the distance of the source from the origin. This implies that for most distances in the USW, the correction term can be written as a low-rank matrix similar to the conformal case, allowing us to multi-beamform efficiently in the nearfield scenario. We begin by writing the Fresnel beamspace matrix ($\mF_f$) as a Hadamard product between the far field beamspace ($\mF_p$) and a low rank matrix $\mL_f \in \mathbb{C}^{B\times M}$
\begin{align*}
    \mF_f = \mF_p \odot \mL_f.
\end{align*}
As before in the conformal case, $\mL_f$ is defined entry-wise using the deviation from the planar far-field array model as
\begin{align}\label{eq:narrowband_nearfield}
    [\mL_f]_{b,m} = e^{-j 2\pi f_c \frac{(\vx_m^T\vu_b)^2}{2rc}}.
\end{align}
The factor $\frac{\vert\vert\vx_m\vert\vert^2_2}{2rc}$ is independent of the beamforming direction therefore it can be applied to $\vy$ as a phase offset in $\mathcal{O}(M)$ computations, and can be ignored going forward. Thus ultimately we are interested in getting a low rank decomposition for the matrix $\mL_f$ defined according to \eqref{eq:narrowband_nearfield}. We first consider the instance of a uniform linear array.

\subsection{Near-field multi-beamforming for ULA}
A uniform $M$-element linear array with inter-sensor spacing of $d= \frac{\lambda}{2}$ is placed along the $z-$axis with its center coinciding with the origin. To simplify the discussion, we assume that the source distance from the origin is $r = a_0 D_p$ where $D_p = \frac{(M-1)\lambda}{2}$ is the aperture (in space) of the linear array and $a_0 > 0$ is a large constant to put the source well in the USW region of the array.
Using this array, the entries of the matrix $\mL_f$ can be simplified to
\begin{align*}
    [\mL_f]_{b,m} = e^{-j2\pi f_c\cos^2{\theta_b}\frac{z_m^2}{2rc}}.
\end{align*}
Following reasoning analogous to the conformal case, the rows of the matrix $\mL_f$ are complex sinusoids at frequencies $f_c\cos^2{\theta_b}$ and a shared set of sampling locations given by
\begin{align}\label{eq:sampling_ula}
    \tau_m = \frac{z_m^2}{2rc}.
\end{align}
Since $\cos^2{\theta_b}\in [0,1]\ \forall \{\theta_b\}_{b=1}^B$, the rows of the matrix $\mL_f$ are complex sinusoids with frequencies in the band $[0,f_c]$. As a result we can apply the Slepian decomposition as done for conformal arrays to get
\begin{align}\label{eq:low_rank_ula}
    \mL_f = \mA^f_{\valpha}\left(\mA^{f}_{\vphi}\right)^T
\end{align}
where $\mA^f_{\valpha} \in \mathbb{C}^{B \times R_f}$ is the matrix of weights for all rows and $\mA^{f}_{\vphi} \in \mathbb{C}^{M \times R_f}$ is the Slepian basis matrix sampled at locations in \eqref{eq:sampling_ula}. Consequently, the rank, $R_f$, in the case of ULA can be estimated as $R_f \approx \lceil f_c T_f\rceil$, with $T_f$ defined as the aperture (in time) of the samples in  \eqref{eq:sampling_ula}
\begin{align}\label{eq:ula_rank}
    T_f &= \max_{m}\frac{z_m^2}{2rc}-\min_{m}\frac{z_m^2}{2rc}\nonumber\\
    \implies T_f &= \frac{(M-1)^2\lambda^2}{32 a_0 \frac{(M-1)\lambda}{2} c} = \frac{(M-1)\lambda}{16 a_0 c}\nonumber \\
    \therefore R_f &\approx \left\lceil f_c \frac{(M-1)\lambda}{16 a_0 c}\right\rceil + L= \left\lceil\frac{M-1}{16 a_0}\right\rceil + L,
\end{align}
where same as before $L$ is a small constant. Next, we take a look at a uniform planar array to analyze the low-rank structure in $\mL_f$ when working with planar arrays.

\subsection{Near-field multi-beamforming for UPA}


We consider an $M$-element uniform planar array arranged on a $\sqrt{M}\times \sqrt{M}$ square grid with its center at the origin. The source is located at a distance $r = a_0 D_p$, where $D_p = \frac{\sqrt{M}-1}{\sqrt{2}}\lambda$ is the array aperture and $a_0$ is a large constant ensuring that the source lies in the USW region. In this case, the matrix $\mL_f$ takes the form
\begin{align}\label{eq:upa_eq}
    \mL_f = \mL_{f,1}\odot\mL_{f,2}\odot\mL_{f,3},
\end{align}
i.e., we can write it as an element-wise product between three matrices with individual entries given by
\begin{align*}
    [\mL_{f,1}]_{b,m} &= e^{-j2\pi f_c \sin^2{\theta_b}\cos^2{\phi_b}\frac{x_m^2}{2rc}},\\
    [\mL_{f,2}]_{b,m} &= e^{-j2\pi f_c \sin^2{\theta_b}\sin^2{\phi_b}\frac{y_m^2}{2rc}},\\
    [\mL_{f,3}]_{b,m} &= e^{-j2\pi f_c \sin^2{\theta_b}\sin{\phi_b}\cos{\phi_b}\frac{y_m x_m}{rc}}.\\
\end{align*}
Along similar lines to the ULA case, the rows of $\{\mL_{f,i}\}_{i=1}^3$ are samples of bandlimited functions with sampling in time defined as
\begin{align*}
    \tau_{m,1} = \frac{x_m^2}{2rc}, \ \tau_{m,2} = \frac{y_m^2}{2rc}, \text{and }\tau_{m,3} = \frac{x_m y_m}{rc},
\end{align*}
and bandwidth $f_c$. The time apertures for each of these sampling patterns can be evaluated as
\begin{align*}
    \T_{f,1} &= \max_m \frac{x_m^2}{2rc}-\min_m\frac{x_m^2}{2rc} = \frac{(\sqrt{M}-1)\lambda}{16\sqrt{2}a_0 c}\\
    \T_{f,2} &= \max_m \frac{y_m^2}{2rc} - \min_m\frac{y_m^2}{2rc} = \frac{(\sqrt{M}-1)\lambda}{16\sqrt{2}a_0 c}\\
    \T_{f,3} &= \max_m \frac{x_m y_m}{rc} - \min_m \frac{x_m y_m}{rc} = \frac{(\sqrt{M}-1)\lambda}{4\sqrt{2}a_0 c}.
\end{align*}

Consequently, the rank estimates for each of the matrices $\{\mL_{f,i}\}_{i=1}^3$ are
\begin{subequations}\label{eq:upa_rank}
    \begin{align}
    R_{f,1} &\approx \left\lceil f_c T_{f,1} \right\rceil  = \left\lceil\frac{\sqrt{M}-1}{16\sqrt{2}a_0}\right\rceil + L_1,\\
    R_{f,2} &\approx \left\lceil f_c T_{f,2} \right\rceil = \left\lceil\frac{\sqrt{M}-1}{16\sqrt{2}a_0}\right\rceil + L_2,\\
    R_{f,3} &\approx \lceil f_c T_{f,3} \rceil = \left\lceil\frac{\sqrt{M}-1}{4\sqrt{2}a_0}\right\rceil + L_3,
\end{align}
\end{subequations}
where $\{L_i\}_{i=1}^3$ are small constants. We can write the beamspace matrix for near-field beamforming in the case of UPA as
\begin{align*}
    \mF_f &\approx \mF_p \odot \mL_{f,1} \odot \mL_{f,2}\odot\mL_{f,3}\\
    \implies \mF_f &\approx \sum_{r_1=1}^{R_{f,1}}\sum_{r_2=1}^{R_{f,2}}\sum_{r_3=1}^{R_{f,3}}\mD_{\vu_{r_i}}\mF_p\mD_{\vv_{r_i}}.
\end{align*}
Thus, for UPAs, we can get a low rank matrix correction $\mL_f$ with rank at most $R_f = R_{f,1}R_{f,2}R_{f,3}$. Note also that, for a UPA, the Fresnel phase is linear in the five sensor-dependent quantities $x_m$, $y_m$, $x_m^2$, $y_m^2$ and $x_m y_m$ that appear in its beamspace matrix, so its direct evaluation is a five-dimensional type-3 NUFFT. Standard libraries support at most three dimensions; FINUFFT, for instance, provides type-3 transforms only up to 3D~\cite{barnett2019parallelnonuniformfastfourier,shih2021cufinufftloadbalancedgpulibrary}. A type-3 NUFFT is therefore impractical for near-field multi-beamforming with UPAs. On the other hand, our low-rank framework implements it as a two-dimensional transform with a few diagonal corrections to account for the near-field distortion.

As in Section~\ref{sec:confomrla_Array}, the Slepian factorization
above is not the only option: one may instead truncate the SVD of the correction
matrix at a suitable singular-value threshold. The rank estimates derived here
then serve as a useful heuristic for choosing the truncation point. For planar
arrays this is a subtle point, since the bound
\[
\text{rank}(\mL_f) \leq \text{rank}(\mL_{f,1})\,\text{rank}(\mL_{f,2})\,\text{rank}(\mL_{f,3}),
\]
means that directly truncating the SVD of the combined matrix $\mL_f$ can yield a
smaller effective rank. The rank analysis for planar arrays should therefore be
read as a worst-case estimate.

\begin{figure}
    \centering
    \subfigure[]{\includegraphics[width=0.23\textwidth]{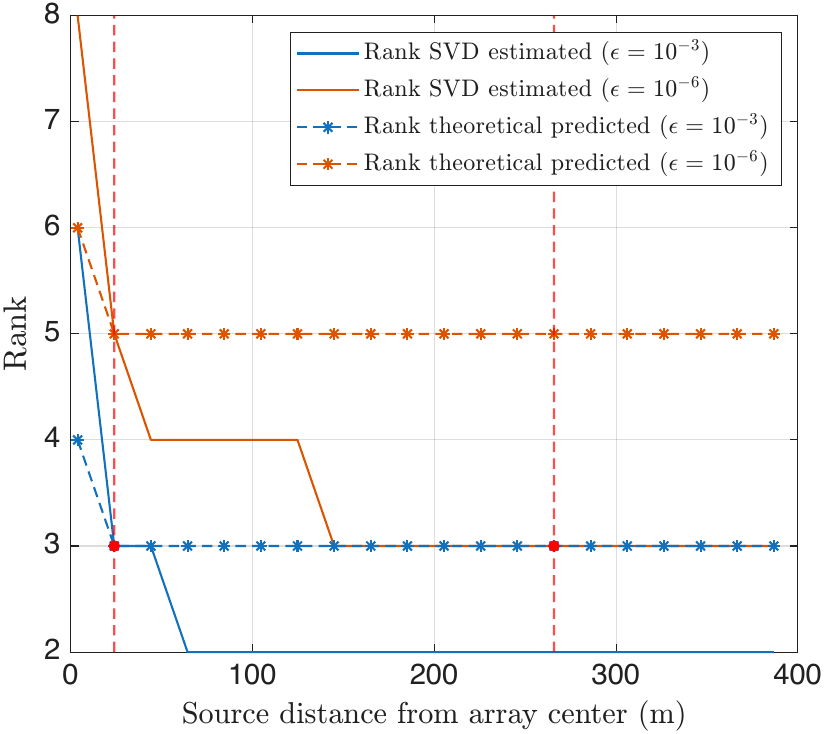}\label{fig:ula_nf_rank_vs_radius}}
    \subfigure[]{\includegraphics[width=0.23\textwidth]{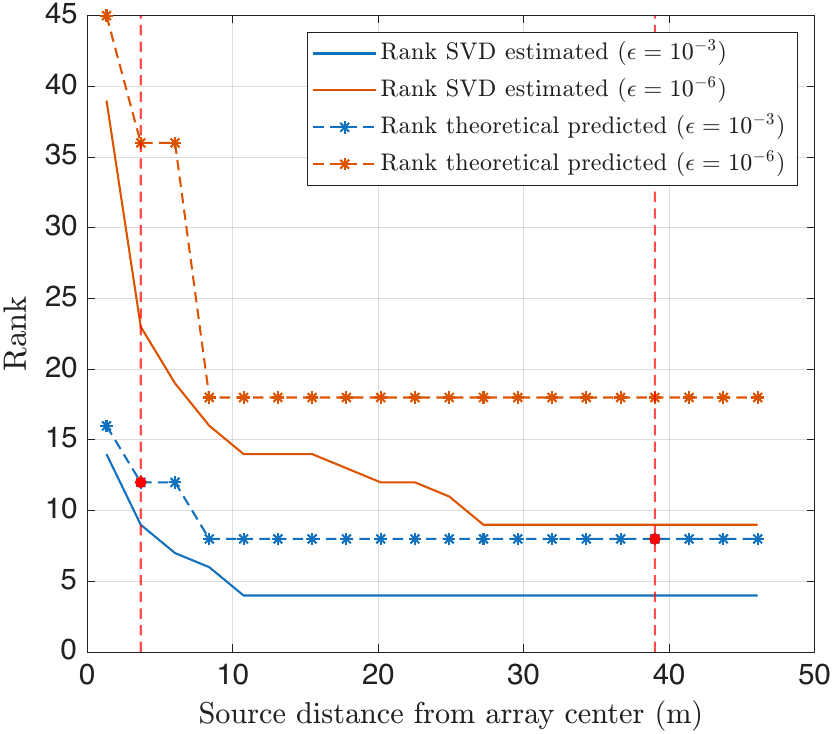}\label{fig:upa_nf_rank_vs_radius}}
    \caption{\sl (a) Rank ($R_f$) vs. the source distance from the array for a $M=128$-element ULA. The solid lines denote the rank estimated via SVD truncation whereas the dashed line illustrate the rank estimated via \eqref{eq:ula_rank}. (b) \sl Rank ($R_f$) vs. the source distance from the array for a $M=1024$-element UPA. The solid lines denote the rank estimated via SVD truncation whereas the dashed line illustrate the rank estimated from the product of ranks in \eqref{eq:upa_rank}. In both figures, the vertical red-dashed lines denotes the rank values used in the beamforming experiments in \ref{subsec:numerical_near_field} for the two source distances.}
\end{figure}



Figures~\ref{fig:ula_nf_rank_vs_radius} and~\ref{fig:upa_nf_rank_vs_radius} plot the rank of the near-field correction matrix against the distance of the source from the array center for the ULA and UPA, respectively. The solid curves report the rank obtained by truncating the SVD of $\mL_f$, while the dashed curves report the estimates predicted by \eqref{eq:ula_rank} and \eqref{eq:upa_rank}, with $\epsilon$ carrying the same interpretation as in Figures~\ref{fig:upa_sphere_rank_vs_radius} and~\ref{fig:upa_cylinder_rank_vs_radius}. In both geometries the rank is largest for sources closest to the array, where the wavefront curvature is most pronounced, and decays to a small value once the source moves well into the USW region. 

Our near-field multi-beamforming algorithm accelerates the formation of multiple beams in the angular domain for a fixed range. Extending this acceleration across range, however, is non-trivial since the matrix $\mL_f$ depends explicitly on the distance from the array and does not exhibit structure across range that would reduce the computational cost.

To address this, we discretize the range, in our target region, into $Q$ points and perform multi-beamforming in all spherical directions at each range location. For beamforming points that do not lie on these $Q$ spherical shells, accurate estimates of the off-grid beams can be obtained through interpolation using the neighboring beam vectors. Furthermore, the number of range discretization points $Q$ is expected to be significantly smaller than $B$, because range resolution of near-field beamforming is typically coarser than the angular resolution. The latter scales directly with array aperture, whereas the former relies on weaker curvature information \cite{wachowiak2026analysisrangeambiguityfunction}.

As a result, the total computational complexity required to perform multi-beamforming across both range and angular dimensions in the near-field becomes $\mathcal{O}(Q R_f M \log M)$, and the required precomputations amount to evaluating $\mL_f$ for $Q$ range points.

\section{Broadband multi-beamforming}
In this section we generalize our low-rank multi-beamforming method to the class of broadband signals. One straightforward way is to use sub-band processing and perform narrowband multi-beamforming at each frequency bin using the approach developed above. In fact we use this broadband multi-beamformer as one of the baselines for our numerical experiments in Section~\ref{sec:numerical_results}. However sub-band processing needs to buffer a lot of samples to overcome the bias incurred by the discretization in the frequency domain. This issue was resolved by the recently proposed FBST where significantly fewer snapshots are required to get a nominal level of bias \cite{singh2025fastbroadbandbeamspacetransformation}. Thus we will focus on augmenting FBST with the low-rank correction to multi-beamform with conformal and near-field arrays in the broadband regime.

When the incoming signal is broadband there is overlap across snapshots, therefore it is crucial to buffer $N>1$ snapshots to exploit the coherence across snapshots. This produces a dense sampling of $MN$ observations according to the model in \eqref{eq:samples_1} that are then stacked into a vector $\vy\in\mathbb{C}^{MN \times 1}$. In FBST the underlying idea is to model the incoming signal as lying close to a subpsace with rank greater than one, i.e.
\begin{align}\label{eq:basis_eq}
    s(t) \approx \sum_{k=1}^K g_k(t)\beta_k,
\end{align}
where $\{g_k(t)\}_{k=1}^K$ are the basis functions used to approximate $s(t)$. In FBST we choose Fourier extension as our basis representation and the dimension $K$ is fixed to be a small multiple of the snapshots $N$, i.e. $K = \mathcal{O}(N)$. This leads to a compact basis representation with $K\ll MN$, making the recovery of $\{\beta_k\}$ from $\vy$ possible. A more comprehensive discussion on the dimensionality of these basis functions can be found in \cite{singh2025fastbroadbandbeamspacetransformation}. Thus, $g_k(t) = e^{j2 \pi f_k t}$, where $f_k \in [-\Omega,\Omega]$ are slightly oversampled (but equidistant) frequencies, the oversampling in these functions is critical to achieve accurate signal representation \cite{adcock2013numericalstabilityfourierextensions, adcock2012resolutionpowerfourierextensions}. Having established the basis representation we can structure broadband beamforming as a linear inverse problem
\begin{align}
    \vy &= \mF(\Theta)\vbeta + \text{noise},\\
    [\mF(\Theta)]_{m,n;k} &= e^{j2\pi f_k n T_s}\cdot e^{- j 2\pi (f_c + f_k)\tau_m(\Theta)}.\notag
\end{align}
The coefficients $\vbeta$ can be recovered by solving a simple regularized least squares
\begin{align}
    \min_{\vbeta}\vert\vert \vy - \mF(\Theta)\vbeta\vert\vert^2_2 + \delta\vert\vert\vbeta\vert\vert^2_2,
\end{align}
that has the closed form solution
\begin{align}\label{eq:fbst_closed}
    \hat{\vbeta}_b = &\underbrace{(\mF(\Theta)^H\mF(\Theta) + \delta\mId)^{-1}}_{\text{I}}\underbrace{\mF^H(\Theta)\vy}_{\text{II}}.
\end{align}
Therefore multi-beamforming in the broadband regime is equivalent to estimating $\vbeta_b$ for multiple look directions $\{\Theta_b\}_{b=1}^B$. Next, we briefly review how FBST performs the computations in \eqref{eq:fbst_closed} efficiently for $B$ look directions. 

\subsection{FBST for multi-beamforming}

FBST achieves log-linear multi-beamforming complexity in the planar far-field case by dividing the computations in \eqref{eq:fbst_closed} into two stages. In the first step, the computations in term-II, called beamvectors $\vw_{\Theta} = \mF^H(\Theta)\vy$, are interpreted as samples along a slanted line in the spatio-temporal Fourier domain. Hence, they can be efficiently evaluated for $B$ directions using the chirp-$z$ transform in $\mathcal{O}(M\log N + B\log B)$ operations per sample. Subsequently, the application of the inverse in term-I in \eqref{eq:fbst_closed} is sped up by exploiting its Toeplitz structure. Since the matrix being inverted is Toeplitz its inverse can be applied efficiently via the Gohberg Semencul formula in $\mathcal{O}(B\log N)$ operations per sample. Thus, FBST provides a straightforward method for log-linear time broadband multi-beamforming that can form $B$ beams on an $M$ element array in $\mathcal{O}(M\log N + B\log B )$ operations per sample.

It is important to note that the Toeplitz structure arises solely from the Fourier extension basis and therefore persists even for arbitrary delay profiles. Consequently, extending FBST to conformal and near-field arrays affects only the efficient computation of the beam vectors, which can be expressed as
\begin{align}
    \begin{bmatrix}
        \vw_{\Theta_1}\\
        \vdots\\
        \vw_{\Theta_B}
    \end{bmatrix} = \underbrace{\begin{bmatrix}
        \mF^H(\Theta_1)\\
        \vdots\\
        \mF^H(\Theta_B)
    \end{bmatrix}}_{\mF^B_p\in\mathbb{C}^{KB\times MN}}\vy.
\end{align}

This formulation closely parallels with narrowband multi-beamforming in \eqref{eq:narrowband_multi}. Each beam vector $\vw_{\Theta}\in\mathbb{C}^{K\times 1}$ plays the role of the beam coefficients $w_{\Theta}$ in the narrowband setting, while $\mF_p^B$ is the broadband analogue of the planar beamspace matrix $\mF_p$. Moreover, the Fourier extension basis consists of complex exponentials, mirroring the structure of the steering vectors in \eqref{eq:narrowband_multi}. These structural similarities suggest that the low-rank correction framework can be extended to FBST. We next establish that this is indeed the case, showing that the framework carries over to the broadband setting with only minor modifications to the rank estimate.

\subsection{Low-rank correction for FBST}

For brevity, we detail the extension of FBST to conformal arrays, noting that a similar approach applies to near-field arrays. We start by looking at each entry in the conformal broadband beamspace matrix, $\mF^B_c$ the broadband analogue of $\mF_c$ in \eqref{eq:lc_svd}
\begin{align}
    [\mF^B_c]_{k,b;m,n} &= e^{-j2\pi f_k nT_s} \cdot e^{j 2\pi (f_c + f_k) \tau^c_m(\Theta_b)},\\
    [\mF^B_c]_{k,b;m,n} &= [\mF^B_p]_{k,b;m,n} \cdot e^{j2\pi (f_c+f_k)\cos\theta\frac{f(x_m,y_m)}{c}},
\end{align}
where $\tau^c_m(\Theta)$ is the conformal delay introduced in \eqref{eq:delay_surf}. Thus for the conformal beamspace we can write
\begin{align}
    \mF_c^B = \mF_p^B \odot \mL_c,
\end{align}
with $\mL_c$ obtained by horizontally stacking identical blocks of matrices $N$ times
\begin{align}
    \mL_c &= \underbrace{\begin{bmatrix}
        \mL^M_c & \mL_c^M &\cdots & \mL^M_c
    \end{bmatrix}}_{\text{Stacked N times}}\\
    [\mL^M_c]_{k,b;m} &= e^{j2\pi (f_c + f_k)\cos\theta \frac{f(x_m,y_m)}{c}}.
\end{align}
Since stacking identical matrices does not change the rank, approximating \(\mL_c^M\) is sufficient for approximating \(\mL_c\). As before, each row of \(\mL_c^M\) is a sinusoid with frequency \((f_c+f_k)\cos\theta\), sampled at locations determined by \(\Tilde{\vtau}\) in \eqref{eq:narrowband_timesamp}, which are common across all rows. The key difference is that the frequencies now span the band \([0,f_c+\Omega]\) to account for the broadband nature of the signal. Accordingly, the rank estimate in \eqref{eq:rank_conformal} generalizes to
\begin{align}
    R_c = \lceil (f_c+\Omega)T_z \rceil + L,
\end{align}
where \(T_z\) and \(L\) retain their interpretations from \eqref{eq:rank_conformal}. The specializations to spherical and cylindrical geometry given by \eqref{eq:rank_spherical_conformal}, \eqref{eq:rank_cylindrical_conformal} remain the same since the inter-sensor distance also scales proportionately to account for the non-negligible bandwidth. Therefore, the time complexity for FBST when applied to conformal arrays is $\mathcal{O}(R_c M\log N + R_cB\log B)$ operations per sample. 

An analogous argument can be made while generalizing the rank estimate, $R_f$, for near-field arrays. The time complexity in this case is $\mathcal{O}(QR_fM\log N + QR_f B\log B)$ for the $Q$ range points outlined in Section~\ref{sec:near_field}.

\begin{figure*}[t]
    \centering
    \subfigure[]{\includegraphics[width=0.24\textwidth]{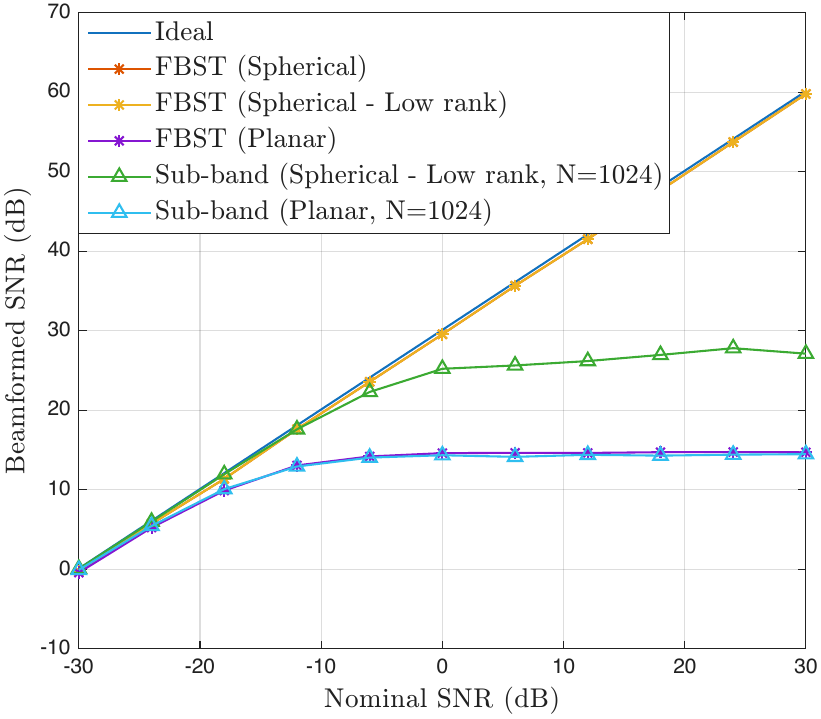}\label{fig:sphere_alg_SNR}}
    \subfigure[]{\includegraphics[width=0.24\textwidth]{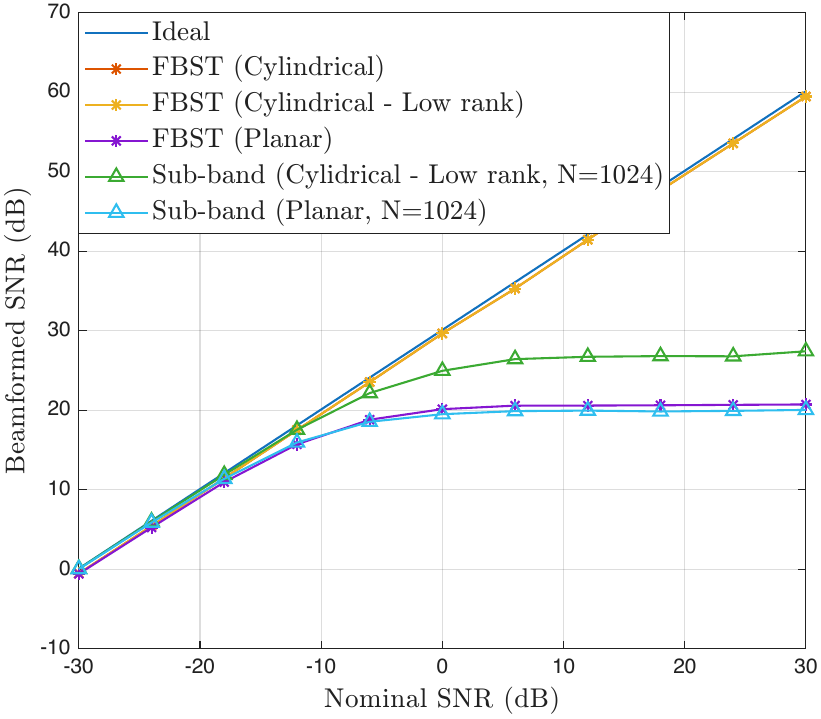}\label{fig:cyl_alg_SNR}}
    \subfigure[]{\includegraphics[width=0.25\textwidth]{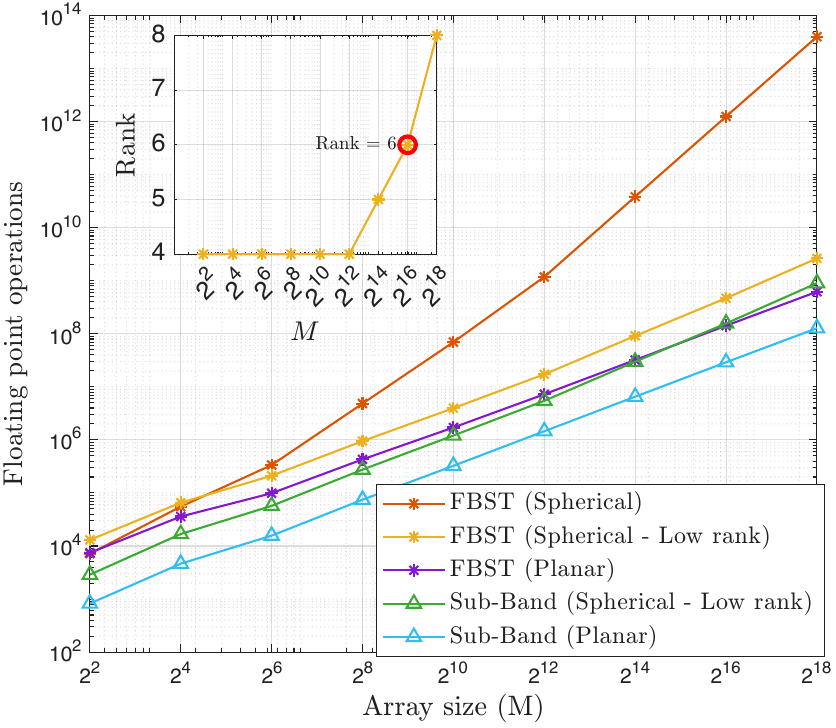}\label{fig:spherical_FLOPS}}
    \subfigure[]{\includegraphics[width=0.25\textwidth]{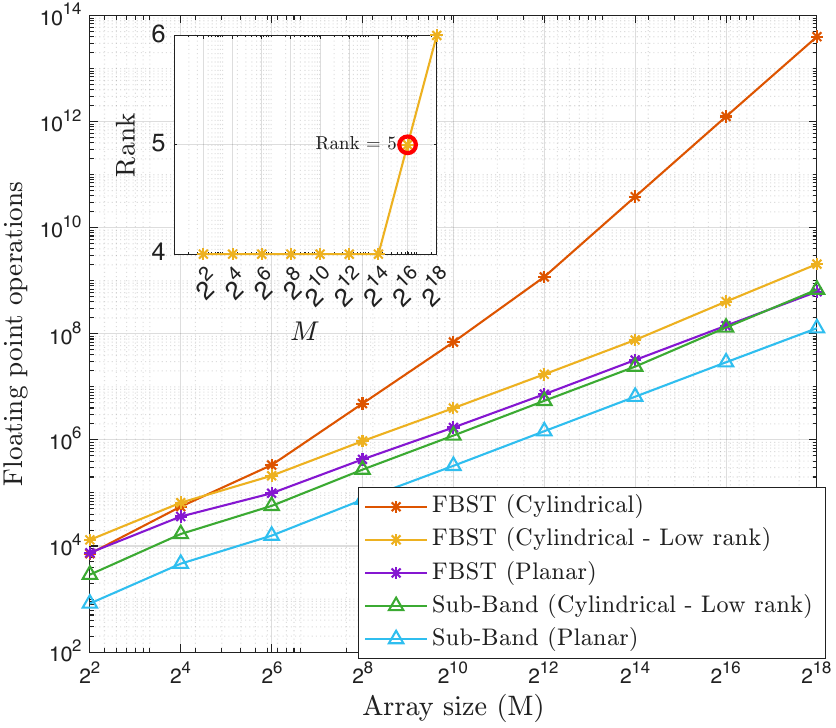}\label{fig:cylindrical_FLOPS}}
    \caption{\sl (a) Beamformed vs. Nominal SNR for a 1024-element array. The array was initially a uniform planar array located in a $32\times 32$ square grid and then wrapped onto a sphere with radius ten times the planar aperture of the array before wrapping. (b) Beamformed vs. Nominal SNR for a 1024-element array. The array was initially a uniform planar array located in a $32\times 32$ square grid and then wrapped onto a cylinder with radius ten times the planar aperture of the array before wrapping. An on-grid angle was chosen to assess the beamforming performance of all the algorithms for both conformal geometries. (c) Floating point operations vs. array size ($M$) for a planar array wrapped around a sphere with radius $S = 10 D_p$. The number of beams formed also scale with the array size. The inset figure plots the rank in \eqref{eq:rank_spherical_conformal} as the array size increases. (d) Floating point operations vs. array size ($M$) for a planar array wrapped around a cylinder with radius $S = 10 D_p$. The number of beams formed also scale with the array size. The inset figure plots the rank in \eqref{eq:rank_cylindrical_conformal} as the array size increases. We can observe that in both cases even for large arrays, e.g., $M=4096$, the rank remains relatively small.}
\end{figure*}

\section{Results}\label{sec:numerical_results}

This section presents numerical results demonstrating the accuracy and computational efficiency of the proposed low-rank correction for conformal and near-field arrays in the broadband regime. Although, due to space constraints, a separate narrowband evaluation is omitted, the results for sub-band processing demonstrate the applicability of the proposed algorithm to narrowband processing.

\subsection{Conformal multi-beamforming}\label{subsec:numerical_conformal}

To evaluate the efficacy of the proposed low-rank correction for conformal arrays, we compare its beamforming performance and computational complexity against two versions of the FBST. First, FBST using the true conformal delay model in \eqref{eq:delay_surf}. In this case the algorithm is highly accurate but it's computational complexity scales as $\mathcal{O}(MBN)$ operations per sample. The second is the baseline FBST implemented for the UPA geometry, which does not account for the conformal distortions. Here the conformal wrapping causes model mismatch leading to a high bias, but is computationally efficient. We also compare our low-rank augmented FBST with sub-band processing fitted with similar low rank computations to account for conformal geometry.

The broadband signal $s(t)$ is modeled as a sum of sinusoids with random coefficients and frequencies drawn from $[-\Omega, \Omega]$, with bandwidth $\Omega = 5$ GHz and carrier frequency $f_c = 20$ GHz. The numerical experiments are conducted on the spherical and cylindrical conformal arrays, introduced in Sections~\ref{subsec:spherical} and \ref{subsec:cylindrical}, respectively. A uniform planar array with $M=1024$ sensors is wrapped around each surface with a radius ten times ($a_0=10$) the planar aperture (see Figures \ref{fig:planar_wrap_sphere} and \ref{fig:planar_wrap_cylinder}). 
The rank $R_c$ is selected according to \eqref{eq:rank_spherical_conformal} and \eqref{eq:rank_cylindrical_conformal} for the two surfaces. These values are also marked by the red-dashed lines in Figures~\ref{fig:upa_sphere_rank_vs_radius}, \ref{fig:upa_cylinder_rank_vs_radius}. The total number of beams, $B$ is commensurate with the array size $M$ and the source is located at an on-grid direction given by $\Theta \approx \left(\frac{\pi}{6}, \frac{\pi}{3}\right)$.

Figures \ref{fig:sphere_alg_SNR} and \ref{fig:cyl_alg_SNR} plot the beamformed SNR as a function of nominal SNR for the two surfaces. Directly applying FBST with a planar array model leads to degraded performance due to a mismatch with the true conformal delay. In contrast, the proposed low-rank correction recovers near-ideal array gain over a wide range of nominal SNRs thus providing comparable beamformed SNR to the FBST evaluated with the exact conformal delay.

The beamformed SNR obtained using sub-band processing is known to saturate early owing to its limited frequency
resolution, and the model mismatch introduced by the conformal geometry adds
further bias, pushing the saturation in beamformed SNR earlier still. While the
limited frequency resolution is a fundamental limitation of frequency-domain
beamformers, the model mismatch can be removed by augmenting it with the same
low rank update. Figures~\ref{fig:sphere_alg_SNR} and \ref{fig:cyl_alg_SNR} show
that the low rank correction for sub-band processing yields a noticeable improvement in the beamformed SNR, though the saturation induced by the limited resolution
persists. Both the planar and the low-rank corrected sub-band processing are implemented with a temporal window of $N=1024$ snapshots.

Figures~\ref{fig:spherical_FLOPS} and \ref{fig:cylindrical_FLOPS} compare the
total floating point operations per sample for the considered methods. While
FBST with the true conformal delay beamforms accurately, it incurs a
significantly higher cost owing to the loss of structure in the beam vector
computation. The proposed method retains computational efficiency while matching
this performance. Relative to the planar FBST, it requires only marginally more
operations and preserves the same asymptotic growth, since the rank $R_c$ remains
small. The same holds for sub-band processing, where the low-rank version is
slightly slower than its planar counterpart but delivers a substantial gain in
beamformed SNR.

\subsection{Near-field multi-beamforming}\label{subsec:numerical_near_field}
We adopt a simulation setup similar to the one described in the previous section to evaluate both the beamforming performance and runtime of the proposed algorithm in the near-field case. The signal delays are generated using \eqref{eq:delay_spherical}, assuming that the source lies within the uniform spherical wave (USW) region.

\begin{figure*}[t]
    \subfigure[]{\includegraphics[width=0.24\textwidth]{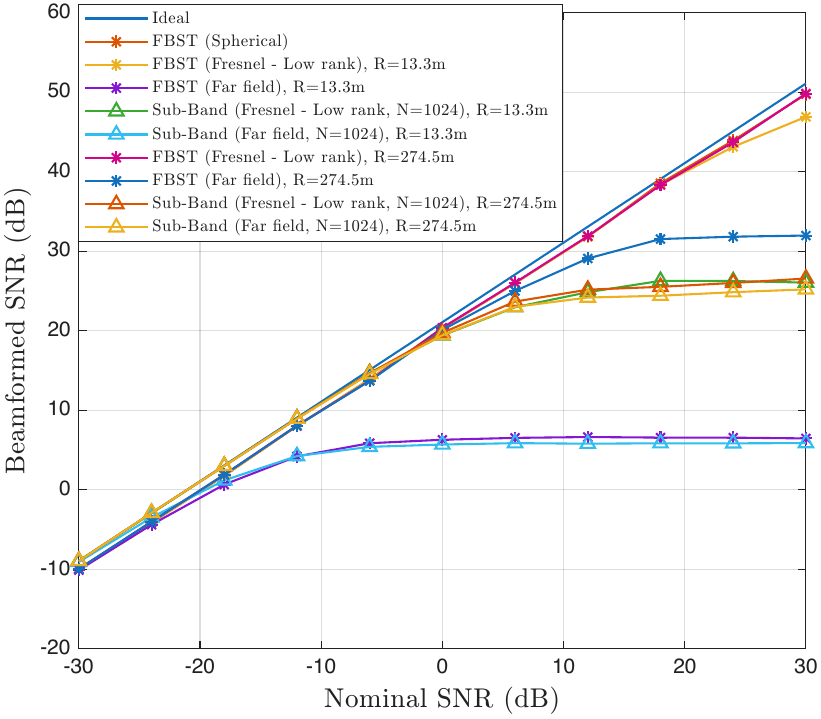}\label{fig:ula_snr}}
    \subfigure[]{\includegraphics[width=0.24\textwidth]{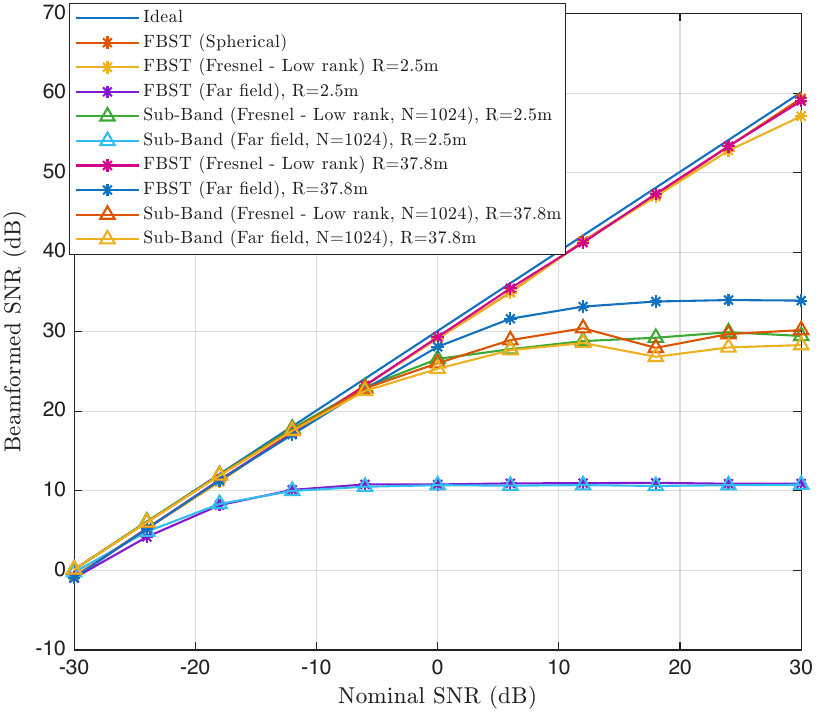}\label{fig:upa_snr}}
    \subfigure[]{\includegraphics[width=0.25\textwidth]{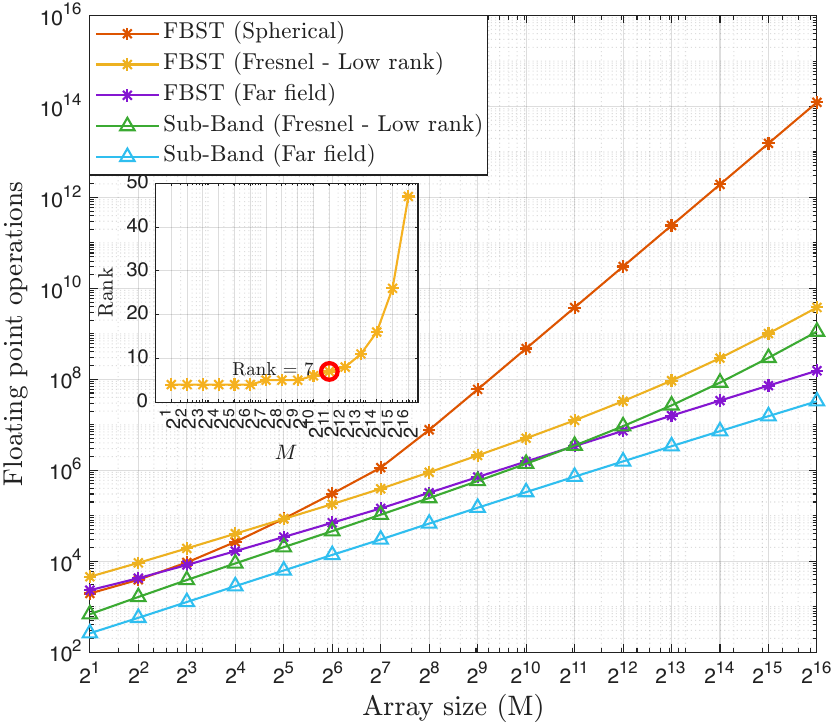}\label{fig:ula_flops}}
    \subfigure[]{\includegraphics[width=0.25\textwidth]{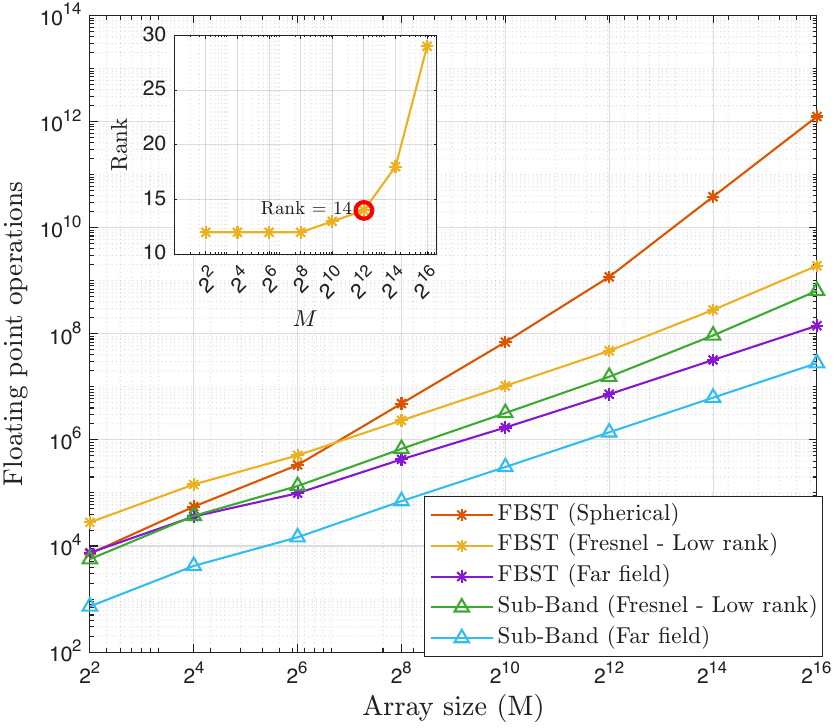}\label{fig:upa_flops}}
    \caption{\sl (a) Beamformed vs. Nominal SNR for a 128-element ULA forming $B=129$ beams in the angle of elevation. (b) Beamformed vs. Nominal SNR for a 1024-element UPA, located in a $32\times 32 $ square grid, forming $B=1300$ beams in the elevation and azimuth angle space. $ Q=20$ range points were selected according to \eqref{eq:sample_q} to beamform across range and an on-grid angle, off-grid range point were chosen to assess the beamforming performance of all the algorithms for both the ULA and UPA. (c) Floating point operations vs. array size ($M$) for a ULA. The number of beams formed also scaled with the array size. The inset figure plots the rank in \eqref{eq:ula_rank} as the array size increases. (d) Floating point operations vs. array size ($M$) for a UPA. The number of beams formed also scaled with the array size. The inset figure plots the product of ranks in \eqref{eq:upa_rank} as the array size increases. $Q=20$ range points were selected according to \eqref{eq:sample_q} to beamform across range for both the array geometries.}
\end{figure*}

To assess performance in the near-field regime, we consider two array geometries. First, a 128-element ULA with half-wavelength spacing $d = \frac{c}{2(f_c + \Omega)}$, where $c$ denotes the speed of light. Second, a 1024-element UPA arranged in a $32 \times 32$ square grid in the $xy$-plane centered at the origin, also with half-wavelength spacing along both axes. The ranks of the correction matrices $\mL_f$ are selected according to \eqref{eq:ula_rank} and \eqref{eq:upa_rank} for the ULA and UPA, respectively.

We simultaneously multi-beamform in angle and range space, in other words, we create $B$ beams looking in multiple directions for each of the $Q$ range locations. For the ULA, a total of $B = 129$ beams are formed, in angle, with the signal arriving from an on-grid direction $\theta \approx \frac{\pi}{3}$. For the UPA, a larger number of beams ($B = 1300$) is considered, since some beams may be imaginary; further details can be found in \cite{singh2025fastbroadbandbeamspacetransformation}. The signal arrives from an on-grid direction $(\theta,\phi) \approx (\frac{\pi}{3},\frac{\pi}{6})$ for the UPA. In both array configurations, beamforming, in range, is performed over a range interval $5D_p \leq r \leq \frac{8D_p^2}{\lambda}$, using $Q = 20$ non-uniformly spaced points. Since the curvature of spherical wavefronts is more pronounced for sources closer to the array, the sampling is denser toward smaller ranges.

Specifically, the range samples are generated as
\begin{align}\label{eq:sample_q}
r_q = 5D_p + \left(\frac{8D_p^2}{\lambda} - 5D_p\right) w_q^\eta,
\end{align}
where $w_q \in [0,1]$ are equispaced samples, and $\eta > 1$ controls the clustering toward the lower end of the interval. In all experiments, $\eta = 2.5$ is used.

We compare the proposed method against several baselines: the standard FBST for far-field beamforming, FBST using the true spherical delay model, and sub-band processing. For sub-band processing, two variants are considered: one based on the far-field (plane-wave) model, and another incorporating low-rank correction to account for spherical wavefronts. Although not shown explicitly, the low-rank correction via the Fresnel approximation can be extended naturally to sub-band processing. In both sub-band methods, the bandwidth is divided into $N = 1024$ equispaced frequencies.

Figures \ref{fig:ula_snr} and \ref{fig:upa_snr} plot the beamformed SNR versus nominal SNR for both array geometries at two representative distances: one near the lower end and one near the upper end of the considered range interval. Beam vectors at these distances are obtained via spline interpolation using five neighboring range samples. The results show that, for sources closer to the array, the far-field versions of FBST and sub-band processing saturate at low nominal SNR due to model mismatch. In contrast, the proposed low-rank FBST, based on the Fresnel approximation, achieves near-ideal array gain over a significantly wider SNR range. Although sub-band processing with near-field correction improves upon the far-field version, it still exhibits early saturation due to the loss of coherence across sub-bands introduced by independent narrowband processing. Similar trends are observed for larger distances: although the far-field approximation improves, it continues to exhibit noticeable performance degradation, whereas the proposed method maintains near-ideal performance.

Figures \ref{fig:ula_flops} and \ref{fig:upa_flops} compare the computational complexity, measured in FLOPs, as the array size increases for linear and planar arrays. The figures plot average FLOPs required to multi-beamform in angle across the $Q=20$ range points selected according to \eqref{eq:sample_q}. As expected, the spherical FBST, which operates using the true delay model given by \eqref{eq:delay_spherical}, achieves accurate beamforming performance, but incurs a significantly higher computational cost, since the beam vectors require $\mathcal{O}(QMBN)$ operations per sample. The inset plots illustrate the scaling of the rank according to \eqref{eq:ula_rank} and \eqref{eq:upa_rank} averaged over the range points. Even for large arrays, the rank remains relatively small and grows slowly with array size. This favorable scaling is reflected in the computational complexity of the proposed algorithm, which exhibits only a modest increase in FLOPs compared to the far-field case. Sub-band processing augmented with the low-rank correction shows a similar asymptotic complexity, but has an inferior beamforming performance as illustrated earlier.

\bibliographystyle{IEEEtran}
\bibliography{IEEEabrv.bib,ref.bib}

\end{document}